\documentclass[
  aps,
  prd,
  reprint,
  superscriptaddress,
  nofootinbib
]{revtex4-2}

\usepackage[utf8]{inputenc}
\usepackage[T1]{fontenc}
\usepackage{amsmath,amssymb,amsthm}
\usepackage{graphicx}
\usepackage{placeins}
\usepackage[hidelinks]{hyperref}
\usepackage{xcolor}
\usepackage{tikz}

\usepackage[normalem]{ulem}
\newcommand{\dd}{\mathrm{d}}
\DeclareMathOperator*{\Tr}{Tr}

\newtheorem{theorem}{Theorem}[section]
\newtheorem{proposition}[theorem]{Proposition}
\newtheorem{lemma}[theorem]{Lemma}
\newtheorem{corollary}[theorem]{Corollary}
\theoremstyle{definition}

\begin{document}


\title{Boundary Contributions to the In-Out Effective Action in Curved Spacetime}

\author{Andr\'es Boasso}
\affiliation{Centro At\'omico Bariloche,
Comisi\'on Nacional de Energ\'ia At\'omica,
R8402AGP Bariloche, Argentina}
\affiliation{Instituto Balseiro, Universidad Nacional de Cuyo,
Centro At\'omico Bariloche, R8402AGP Bariloche, Argentina}

\author{Francisco D. Mazzitelli}
\affiliation{Centro At\'omico Bariloche,
Comisi\'on Nacional de Energ\'ia At\'omica,
R8402AGP Bariloche, Argentina}
\affiliation{Instituto Balseiro, Universidad Nacional de Cuyo,
Centro At\'omico Bariloche, R8402AGP Bariloche, Argentina}

\date{\today}

\begin{abstract}
We investigate the role of initial and final quantum states in reconstructing the imaginary part of the in-out effective action from the Feynman propagator in quantum field theory on curved spacetimes. Differentiating the effective action with respect to the squared mass yields the space-time integral of the coincident Feynman propagator together with a boundary contribution arising from the mass dependence of the initial and final wave functionals.  We establish sufficient conditions for the boundary contribution to vanish in spatially flat FLRW spacetimes, based on the asymptotic adiabatic behavior of the modes, the ultraviolet properties of the boundary states, and the oscillatory behavior of momentum or mass integrals. These conditions clarify when the imaginary part of the effective action can be reconstructed from the mass-integrated Feynman propagator alone. We apply the criteria to asymptotically static backgrounds and power-law cosmologies, identifying parameter ranges in which the reconstruction is valid, either at fixed mass or after mass integration. We also analyze examples where boundary contributions remain nonzero, including de Sitter spacetime. Our results provide a systematic characterization of the circumstances under which the propagator and Bogoliubov approaches to vacuum persistence agree.
\end{abstract}

\maketitle


\section{Introduction}

The effective action is the central object that encodes the quantum dynamics of
fields on curved backgrounds. Its different versions answer different physical
questions. The Euclidean effective action, defined on Riemannian sections or on
compact Euclidean manifolds, is the natural tool to compute thermodynamic
quantities and one-loop partition functions, and it underlies the semiclassical
treatment of gravitational thermodynamics. The in-in
(Schwinger--Keldysh) effective action generates real and causal equations of
motion for expectation values, and in particular the semiclassical Einstein
equations with the renormalized stress-energy tensor as
source. The in-out effective
action $\Gamma$, defined through $\langle \mathrm{out}|\mathrm{in}\rangle = e^{i\Gamma}$, is instead the
generating object for transition amplitudes. Its imaginary part determines the
vacuum persistence probability,
$|\langle \mathrm{out}|\mathrm{in}\rangle|^2 = e^{-2\,\mathrm{Im}\,\Gamma}$, and hence the total
probability of particle creation by an external field or by the expansion of the
universe. 

A standard route to compute the effective action is formal: one
differentiates $\Gamma$ with respect to $m^2$, which yields the coincident
Feynman propagator integrated over spacetime, and then integrates back in $m^2$. This is the method used in most textbook and
research calculations \cite{Dowker:1975tf,BirrellDavies1982,Parker:2009uva,Das:2006wg, Akhmedov:2019esv}. An alternative, 
which does not make use of the propagator, is to compute the vacuum persistence
amplitude directly from the Bogoliubov coefficients relating the in and out
mode bases, which gives $|\langle {\mathrm{out}}|{\mathrm{in}}\rangle|^2$ as a product over independent mode pairs of
$|\alpha_k|^{-2}$ in the bosonic case \cite{Parker1969}. Both approaches are expected to agree.
It has been recently emphasized, however, that this is not always the case,
with de~Sitter space as the paradigmatic example \cite{Akhmedov2025,ZhouZhang2026}. The origin
of the discrepancy lies in the dependence on $m^2$ of the boundary states, which
is overlooked when only the propagator term is retained in the $m^2$-derivative
of $\Gamma$. For in and out vacua defined by chosen mode bases, it has been shown
that including the boundary contribution restores the agreement with the
Bogoliubov result for the vacuum persistence probability.

The issue of how to define in and out vacua is an old one in quantum field
theory in curved spacetime. Apart from highly symmetric situations there is no
preferred vacuum; in fact, no locally covariant prescription can select one in
every globally hyperbolic spacetime~\cite{FewsterVerch2012}. The notion of
particle is unambiguous only when the geometry becomes asymptotically static,
or the evolution adiabatic~\cite{Parker1969}. Several works \cite{Fulling1979, Castagnino:1986ga}  analyzed under which conditions
the in and out states are well defined and related by a proper Bogoliubov
transformation, that is, one implementable as a unitary map on Fock space,
which requires a finite number of created particles,
$\sum_{\mathbf k}|\beta_k|^2<\infty$ (in spatially flat FLRW spacetimes this
condition must be understood per unit comoving volume, or for compact spatial
sections, since the total number of created particles grows with the
volume). A second
requirement is that the states have the Hadamard ultraviolet structure, so that
the two-point functions can be renormalized with local geometric counterterms
and the stress-energy tensor is well defined~\cite{Mazzitelli1987,Mottola2000,HollandsWald2015}. This
requirement rules out the simplest prescription, namely choosing at a given
time the state that minimizes the instantaneous energy, i.e., that
diagonalizes the Hamiltonian. Such a state agrees with the adiabatic expansion
only at zeroth order, so it is not Hadamard in general; moreover, the result
depends on the choice of canonical variables~\cite{Fulling1979, Weiss:1986gg,Mazzitelli1987}.
Two refinements avoid these problems. One can instead demand that the
renormalized energy-momentum tensor vanish mode by mode at a given instant,
which selects at most one homogeneous and isotropic instantaneous vacuum, of
fourth adiabatic order~\cite{AgulloNelsonAshtekar2015}.
Alternatively, one can minimize the energy density smeared in time with a test
function, a procedure motivated by the lower bounds that quantum energy
inequalities place on smeared energy densities~\cite{Fewster2000}. The
resulting states of low energy are Hadamard~\cite{Olbermann2007} and have been
generalized to other homogeneous and inhomogeneous
backgrounds~\cite{ThemBrum2013,DegnerVerch2010,NadalGisbert2023}. Adiabatic
vacua~\cite{Parker1969,LudersRoberts1990,JunkerSchrohe2002} are
approximations to the states of low energy; those of sufficiently high order
suffice for the
renormalization of the stress-energy
tensor~\cite{JunkerSchrohe2002,Mazzitelli1987,Mottola2000}.

In this paper we address the question of whether these  conditions, a
well-defined Bogoliubov transformation and Hadamard behavior of the boundary
states, are sufficient to guarantee that the in-out effective action can be
reconstructed from the mass-integrated coincident Feynman propagator alone.
More generally, we ask under which conditions the boundary term generated by the
mass dependence of the wavefunctionals drops out of the imaginary part of
$\Gamma$, so that the propagator and Bogoliubov prescriptions coincide up to a
mass-independent constant. We restrict ourselves to Gaussian boundary states
and, for the explicit analysis, to spatially flat FLRW spacetimes, where the
boundary contribution reduces to momentum integrals whose convergence can be
studied with tools from Fourier analysis. 

The paper is organized as follows. In
Sec.~II we derive the boundary contribution for general Gaussian vacuum
functionals. In Sec.~III we specialize to FLRW and obtain it in terms of the
Bogoliubov coefficients and the WKB modes, and we state the hypotheses on the
boundary states (Hadamard structure, adiabatic vacua) under which we establish
the vanishing of the boundary term. Section IV contains cosmological examples with vanishing and nonvanishing boundary terms. The conclusions of our work are contained in Sec. V. In the appendices we include some details of the calculations.  

\section{Functional integral and boundary contributions}
\label{sec:functional-integral}
We assume a $D$-dimensional globally hyperbolic spacetime $\mathcal{M}$ endowed with a Lorentzian metric $g_{\mu\nu}$, for which we adopt the mostly plus $(-,+,+,+,\dots)$ signature convention. The spacetime can be foliated by $d\text{-dimensional}$ Cauchy surfaces $\Sigma_t$ labeled by the time coordinate $t$,
\begin{equation}
\mathcal{M}=\bigcup_t\Sigma_t,
\label{eq:manifold}
\end{equation}
where $d:=D-1$ and $t$ takes values in an interval of $\mathbb{R}$. Although the general functional-integral framework can be extended to other fields, in this work we focus on a real scalar field of mass $m$ defined on $\mathcal{M}$ and nonminimally coupled to the curvature. The classical action $S$ is obtained by integrating the Lagrangian $\mathcal{L}$ over $\mathcal{M}$,
\begin{multline}
S=\int_{\mathcal{M}}\dd^D x\,\sqrt{g}\,\mathcal{L},\\
\mathcal{L}=-\frac{1}{2}\partial^\mu\phi\,\partial_\mu\phi-\frac{1}{2}\left(m^2+\xi R\right)\phi^2,
\label{eq:action}
\end{multline}
where $g:=|\det g_{\mu\nu}|$, $R$ is the Ricci scalar of the background, and $\xi$ is the dimensionless coupling constant. We take $t=x^0$ to increase toward the future.

In this framework, we fix two Cauchy surfaces $\Sigma_{\mathrm{i}}:=\Sigma_{t_{\mathrm{i}}}$ and $\Sigma_{\mathrm{f}}:=\Sigma_{t_{\mathrm{f}}}$ with $t_{\mathrm{i}}<t_{\mathrm{f}}$, and consider the finite-time action
\begin{equation}
S_{\mathrm{fi}}=\int_{t_{\mathrm{i}}}^{t_{\mathrm{f}}}\dd t\int_{\Sigma_t}\dd^d \mathbf{x}\,\sqrt{g}\,\mathcal{L}.
\label{eq:finite_action}
\end{equation}
We consider quantum states $|\mathrm{in}\rangle$ and $|\mathrm{out}\rangle$ in the Heisenberg picture. These states are specified independently of the choice of the Cauchy surfaces $\Sigma_{\mathrm{i}}$ and $\Sigma_{\mathrm{f}}$, which delimit the finite-time action. The probability amplitude between these states can be expressed using a path integral:
\begin{equation}
\langle\mathrm{out}|\mathrm{in}\rangle=Z=e^{i\,\Gamma}=\int\mathcal{D}\phi\,\Psi_{\mathrm{in}}\Psi_{\mathrm{out}}^*\,e^{i\,S_{\mathrm{fi}}},
\label{eq:Z_definition}
\end{equation}
where the wavefunctionals $\Psi_{\mathrm{in}}$ and $\Psi_{\mathrm{out}}$ represent the quantum states $|\mathrm{in}\rangle$ and $|\mathrm{out}\rangle$ in the configuration representation evaluated at times $t_{\mathrm{i}}$ and $t_{\mathrm{f}}$, respectively:
\begin{equation}
\Psi_{\mathrm{in}}=\langle t_{\mathrm{i}},\phi_{\mathrm{i}}|\mathrm{in}\rangle,\qquad \Psi_{\mathrm{out}}=\langle t_{\mathrm{f}},\phi_{\mathrm{f}}|\mathrm{out}\rangle.
\label{eq:wave_functionals}
\end{equation}
The functionals are evaluated at the boundary field configurations $\phi_{\mathrm{i}}:=\phi|_{\Sigma_{\mathrm{i}}}$ and $\phi_{\mathrm{f}}:=\phi|_{\Sigma_{\mathrm{f}}}$, while the functional measure $\mathcal{D}\phi$ includes integration over these field configurations on both boundary surfaces. Equation~\eqref{eq:Z_definition} defines the in-out effective action $\Gamma$, which is independent of $t_{\mathrm{i}}$ and $t_{\mathrm{f}}$ for the fixed states $|\mathrm{in}\rangle$ and $|\mathrm{out}\rangle$. The Cauchy surfaces $\Sigma_{\mathrm{i}}$ and $\Sigma_{\mathrm{f}}$ serve only to delimit the action $S_{\mathrm{fi}}$ and specify where the wavefunctionals are evaluated; the corresponding time dependences cancel in the amplitude.

Differentiating the amplitude in Eq.~\eqref{eq:Z_definition} with respect to $m^2$ yields an integrated two-point function in the coincidence limit, together with contributions from the boundary wavefunctionals. In fact,
\begin{equation}
    \partial_{m^2}\Gamma=\langle\partial_{m^2}S_{\mathrm{fi}}\rangle+B_{\mathrm{fi}},
    \label{eq:boundary_decomposition}
\end{equation}
where the boundary contribution is given by
\begin{equation}
    B_{\mathrm{fi}}=-i \left(\langle\partial_{m^2}\log\Psi_{\mathrm{in}}\rangle + \langle\partial_{m^2}\log\Psi_{\mathrm{out}}^*\rangle\right).
\label{eq:boundary1}
\end{equation}
 For correlators generated by the path integral in Eq.~\eqref{eq:Z_definition}, we use the shorthand notation
\begin{equation}
    \langle\mathcal{O}\rangle := \frac{\langle\mathrm{out}|\mathrm{T}\,\mathcal{O}|\mathrm{in}\rangle}{\langle\mathrm{out}|\mathrm{in}\rangle} = \frac{1}{Z}\int\mathcal{D}\phi\, \mathcal{O}\,\Psi_{\mathrm{in}}\Psi_{\mathrm{out}}^*\,e^{i\,S_{\mathrm{fi}}},
\label{eq:mean_value}
\end{equation}
where $\mathrm{T}$ denotes the time-ordering operator.
The Feynman propagator of the field $\phi$, defined through the time-ordered two-point function
\begin{equation}
i\,G_{\mathrm{F}}(x;x')=\langle\phi(x)\phi(x')\rangle,
\label{eq:field_Feynamn}
\end{equation}
enters the first term on the right-hand side of Eq.~\eqref{eq:boundary_decomposition}:
\begin{equation}
\langle\partial_{m^2}S_{\mathrm{fi}}\rangle=-\frac{i}{2}\int_{t_{\mathrm{i}}}^{t_{\mathrm{f}}}\dd t\int_{\Sigma_t}\dd^d \mathbf{x}\,\sqrt{g}\,G_{\mathrm{F}}(x;x).
\label{eq:Feynman_integral}
\end{equation}
The coincidence limit in Eq.~\eqref{eq:Feynman_integral} is understood to be regularized using a prescription consistent with a covariant renormalization of the effective action. The contribution $B_{\mathrm{fi}}$ in Eq.~\eqref{eq:boundary_decomposition} arises from the mass dependence of the wavefunctionals $\Psi_{\mathrm{in}}$ and $\Psi_{\mathrm{out}}$.

The role of the mass dependence of the initial and final vacuum wavefunctionals in the discrepancy between the Bogoliubov and propagator prescriptions was previously emphasized by Akhmedov et al.~\cite{Akhmedov2025}. For in- and out-vacua defined by chosen mode bases, Zhou and Zhang \cite{ZhouZhang2026} recently showed that including the boundary contribution in Eq.~\eqref{eq:boundary_decomposition} restores agreement with the Bogoliubov result for the vacuum persistence probability. The full effective action agrees up to a real contribution associated with the phase convention for the endpoint states. Our goal in this work is to establish conditions under which the imaginary part of the in-out effective action can be reconstructed from the mass-integrated coincident Feynman propagator alone.

\subsection{Gaussian vacuum functionals}
\label{subsec:gaussian-vacua}
We restrict our analysis to boundary states represented by centered Gaussian wavefunctionals. These include a broad class of vacuum states. We therefore write the wavefunctionals of these states at a generic time $t$ as
\begin{equation}
    \Psi_{r}=N_{r}(t)\,e^{-\frac{1}{2}\phi\cdot A_{r}(t)\cdot\phi},\qquad r=\mathrm{in},\mathrm{out},
    \label{eq:functional}
\end{equation}
where the dots denote contractions over spatial arguments with the induced volume measure on $\Sigma_t$, for both operators and field configurations. For two operators $U$ and $V$, this rule gives
\begin{equation}
    (U\cdot V)(t;\mathbf{x},\mathbf{x}'):=\int_{\Sigma_t}\dd\Sigma_{\mathbf{y}}\,U(t;\mathbf{x},\mathbf{y})V(t;\mathbf{y},\mathbf{x}').
    \label{eq:inner_prod}
\end{equation}
Here, $h_{ij}$ denotes the metric induced by $g_{\mu\nu}$ on $\Sigma_t$, $h:=|\det(h_{ij})|$, and $\dd\Sigma_{\mathbf{y}}:=\dd^d\mathbf{y}\sqrt{h(t,\mathbf{y})}$. We use the same symbol for an operator and its kernel, with explicit spatial arguments identifying the latter. The same contraction rule gives the expression appearing in the exponent of Eq.~\eqref{eq:functional}:
\begin{equation}
    (\phi\cdot A_{r}\cdot\phi)(t):=\int_{\Sigma_t}\dd\Sigma_{\mathbf{x}}\dd\Sigma_{\mathbf{y}}\,\phi(t,\mathbf{x})A_{r}(t;\mathbf{x},\mathbf{y})\phi(t,\mathbf{y}),
\end{equation}
where $\Psi_{r}=\Psi_{r}[\phi,t]$ denotes the wavefunctional of the corresponding quantum state in the Schrödinger picture at time $t$. We take the kernels to be symmetric, \mbox{$A_{r}(t;\mathbf{x},\mathbf{y})=A_{r}(t;\mathbf{y},\mathbf{x})$}, with strictly positive real parts, \mbox{$\frac{1}{2}(A_{r}+A_{r}^{*})>0$}. The Gaussian kernels $A_{r}$ are determined by the data specifying the corresponding quantum states, while their time evolution is obtained from the functional Schrödinger equation,
\begin{equation}
    H(t)|\Psi_{r}(t)\rangle=i\partial_t|\Psi_{r}(t)\rangle,
\end{equation}
with $H(t)$ the Hamiltonian of the quantum theory. The normalization factors $N_{r}(t)$ are determined, up to a time-independent phase, by the functional Schrödinger equation and the normalization condition
\begin{equation}
    \int\mathcal{D}\phi\,|\Psi_{r}[\phi]|^2=1.
    \label{eq:normalization}
\end{equation}
Unitary evolution ensures that Eq.~\eqref{eq:normalization} is satisfied for all times once it is imposed on the corresponding boundary surface. For our purposes, specifying the kernels $A_{r}$ at a given time amounts to choosing normalized Gaussian states, up to an overall phase.

Substituting the Gaussian wavefunctionals of Eq.~\eqref{eq:functional} into Eq.~\eqref{eq:boundary1} gives
\begin{multline}
    B_{\mathrm{fi}}=-i\partial_{m^2}\log N_{\mathrm{in}}-i\partial_{m^2}\log N_{\mathrm{out}}^*\\
    -\frac{1}{2}\left[\Tr_{\Sigma_{\mathrm{i}}}(G_{\mathrm{F}}\cdot\partial_{m^2}A_{\mathrm{in}})+\Tr_{\Sigma_{\mathrm{f}}}(G_{\mathrm{F}}\cdot\partial_{m^2}A_{\mathrm{out}}^{*})\right],
    \label{eq:boundary2}
\end{multline}
where $N_{\mathrm{in}}$ and $N_{\mathrm{out}}$ are evaluated at $t_{\mathrm{i}}$ and $t_{\mathrm{f}}$, respectively. The propagator in each trace is restricted to the corresponding Cauchy surface:
\begin{equation}
\begin{aligned}
    \Tr_{\Sigma_{\mathrm{i}}}&(G_{\mathrm{F}}\cdot\partial_{m^2}A_{\mathrm{in}})\\
    &=\int_{\Sigma_{\mathrm{i}}}\dd\Sigma_{\mathbf{x}}\dd\Sigma_{\mathbf{y}}\,G_{\mathrm{F}}(t_{\mathrm{i}},\mathbf{x};t_{\mathrm{i}},\mathbf{y})\partial_{m^2}A_{\mathrm{in}}(t_{\mathrm{i}};\mathbf{y},\mathbf{x}),\\
    \Tr_{\Sigma_{\mathrm{f}}}&(G_{\mathrm{F}}\cdot\partial_{m^2}A_{\mathrm{out}}^{*})\\
    &=\int_{\Sigma_{\mathrm{f}}}\dd\Sigma_{\mathbf{x}}\dd\Sigma_{\mathbf{y}}\,G_{\mathrm{F}}(t_{\mathrm{f}},\mathbf{x};t_{\mathrm{f}},\mathbf{y})\partial_{m^2}A_{\mathrm{out}}^{*}(t_{\mathrm{f}};\mathbf{y},\mathbf{x}).
\end{aligned}
\label{eq:boundary_traces}
\end{equation}

We are interested in the imaginary part of the boundary contribution, $\mathrm{Im}\,B_{\mathrm{fi}}$. We first use Eq.~\eqref{eq:normalization} to evaluate the terms involving the normalization factors in Eq.~\eqref{eq:boundary2}. Substituting the Gaussian form of $\Psi_{r}$ gives
\begin{multline}
    1=|N_{r}|^2\int\mathcal{D}\phi\,e^{-\frac{1}{2}\phi\cdot(A_{r}+A_{r}^{*})\cdot\phi}\\
    \propto|N_{r}|^2\left[\det_{\Sigma_t}\left(\frac{A_{r}+A_{r}^{*}}{2}\right)\right]^{-1/2},
\end{multline}
where all quantities are evaluated on the same arbitrary Cauchy surface $\Sigma_t$. The proportionality factor is independent of $m^2$, so differentiating yields
\begin{equation}
    \mathrm{Re}\left[\partial_{m^2}\log N_{r}\right]=\frac{1}{2}\mathrm{Re}\left[\Tr_{\Sigma_t}\left[(\partial_{m^2}A_{r})\cdot(A_{r}+A_{r}^{*})^{-1}\right]\right].
\label{eq:log_N}
\end{equation}
Here, the inverse of the operator $(A_{r}+A_{r}^{*})$ is defined with respect to the composition rule in Eq.~\eqref{eq:inner_prod}. Since this operator is real, the same identity holds with $N_{r}$ and $A_{r}$ replaced by their complex conjugates. Applying Eq.~\eqref{eq:log_N} to the initial and final states on $\Sigma_{\mathrm{i}}$ and $\Sigma_{\mathrm{f}}$, respectively, and substituting the results into Eq.~\eqref{eq:boundary2}, we obtain
\begin{equation}
    \mathrm{Im}\,B_{\mathrm{fi}}=b_{\mathrm{i}}(t_{\mathrm{i}})+b_{\mathrm{f}}(t_{\mathrm{f}}),
\label{eq:boundary_real_traces}
\end{equation}
where
\begin{equation}
\begin{aligned}
    b_{\mathrm{i}}(t_{\mathrm{i}})&=\frac{1}{2}\mathrm{Re}\Big[\Tr_{\Sigma_{\mathrm{i}}}\left[(\partial_{m^2}A_{\mathrm{in}})\cdot\left(i\,G_{\mathrm{F}}\!-\!(A_{\mathrm{in}}\!+\!A_{\mathrm{in}}^{*})^{-1}\right)\right]\Big],\\
    b_{\mathrm{f}}(t_{\mathrm{f}})&=\frac{1}{2}\mathrm{Re}\Big[\Tr_{\Sigma_{\mathrm{f}}}\left[(\partial_{m^2}A_{\mathrm{out}}^{*})\cdot\left(i\,G_{\mathrm{F}}\!-\!(A_{\mathrm{out}}\!+\!A_{\mathrm{out}}^{*})^{-1}\right)\right]\Big].
\end{aligned}
\label{eq:traces_b}
\end{equation}
All kernels in the first and second lines are evaluated at $t_{\mathrm{i}}$ and $t_{\mathrm{f}}$, respectively.

The traces on the Cauchy surfaces $\Sigma_{\mathrm{i}}$ and $\Sigma_{\mathrm{f}}$ involve mixed contributions: each depends on the kernel prescribed at the corresponding endpoint and on the Feynman propagator, which contains information about both in and out states and the evolution between the two surfaces. For vacuum states defined by a choice of mode bases, these contributions can be expressed in terms of the corresponding modes and the Bogoliubov coefficients relating the two bases. To establish conditions under which the boundary contributions vanish, we study the convergence of the traces in Eq.~\eqref{eq:traces_b}. Although this analysis is difficult in a general background, for spatially flat FLRW spacetimes and homogeneous and isotropic states, the traces per unit comoving volume reduce to momentum integrals, allowing us to use tools from Fourier analysis.

\section{Momentum-space representation in FLRW spacetime}
\label{sec:FLRW}
In addition to simplifying the evaluation of the boundary traces in Eq.~\eqref{eq:traces_b}, spatially flat FLRW spacetimes allow us to construct the Gaussian kernels of homogeneous and isotropic vacuum states in terms of solutions of the decoupled mode equations.

We consider a spatially flat FLRW spacetime with the line element given by
\begin{equation}
    \dd s^2=a^2(\eta)\left(-\dd \eta^2+\dd x^i\dd x_i\right),
    \label{eq:FLRW_metric}
\end{equation}
where Latin indices are contracted using the Kronecker delta. We take the conformal time $\eta$ as the time coordinate. The induced volume element on the Cauchy surface $\Sigma_\eta$ is $\dd\Sigma_{\mathbf{x}}=a^d(\eta)\dd^d\mathbf{x}$. To further simplify the analysis, we rescale the quantum field as $\chi=a^{(d-1)/2}\phi$. In terms of the rescaled field, integration by parts in Eq.~\eqref{eq:finite_action} gives
\begin{multline}
    S_{\mathrm{fi}}=\frac{1}{2}\int_{\eta_{\mathrm{i}}}^{\eta_{\mathrm{f}}}\dd\eta\int\dd^d\mathbf{x}\,
    \Bigl[(\chi')^2-\partial^i\chi\,\partial_i\chi\\
    -a^2\bigl(m^2+(\xi-\xi_D)R\bigr)\chi^2\Bigr]\\
    -\frac{d-1}{4}\left(\left.\frac{a'}{a}\int\dd^d\mathbf{x}\,\chi^2\right)\right|_{\eta=\eta_{\mathrm{i}}}^{\eta=\eta_{\mathrm{f}}},
    \label{eq:FLRW_action}
\end{multline}
where $\xi_D=\frac{D-2}{4(D-1)}$ is the conformal coupling constant. Here, primes denote derivatives with respect to $\eta$. The last term in Eq.~\eqref{eq:FLRW_action} arises from integration by parts and is independent of $m^2$. Although the field rescaling changes the propagator, Eq.~\eqref{eq:boundary_decomposition} retains its form. In particular, we obtain
\begin{equation}
    \langle\partial_{m^2}S_{\mathrm{fi}}\rangle=-\frac{i}{2}\int_{\eta_{\mathrm{i}}}^{\eta_{\mathrm{f}}}\dd\eta\,a^2(\eta)\int\dd^d\mathbf{x}\,G_{\mathrm{F}}^\chi(x;x),
    \label{eq:Feynman_integral_chi}
\end{equation}
where $i\,G_{\mathrm{F}}^\chi(x;x')=\langle\chi(x)\chi(x')\rangle$, with $x=(\eta,\mathbf{x})$.

We define the spatial Fourier transform of an operator $\mathcal{O}$ as
\begin{equation}
    \mathcal{O}(\eta,\mathbf{k})=\int\dd^d\mathbf{x}\,\mathcal{O}(\eta,\mathbf{x})\,e^{-i\,k^i x_i},
    \label{eq:Fourier}
\end{equation}
where $\mathbf{k}$ denotes the comoving momentum.

The equation of motion derived from the action in Eq.~\eqref{eq:FLRW_action} can be written in terms of the Fourier transform of the field $\chi$ as
\begin{multline}
    \chi''(\eta,\mathbf{k})+\omega_k^2(\eta)\chi(\eta,\mathbf{k})=0,\\
    \omega_k^2(\eta):=k^2+a^2(\eta)\left[m^2+(\xi-\xi_D)R(\eta)\right],
    \label{eq:mode_eq}
\end{multline}
where $k=\sqrt{k^ik_i}$.

For each $r=\mathrm{in},\mathrm{out}$, we choose a set of solutions $\{u_k^{(r)}(\eta)\}$ of Eq.~\eqref{eq:mode_eq} satisfying the Wronskian condition $u_k^{(r)}({u'_k}^{(r)})^{*}-{u'_k}^{(r)}(u_k^{(r)})^{*}=i$. The corresponding ladder operators $c_{\mathbf{k}}^{(r)}$ and $c_{\mathbf{k}}^{(r)\dagger}$ are defined through the mode expansion
\begin{equation}
    \chi(\eta,\mathbf{x})=\int\frac{\dd^d\mathbf{k}}{(2\pi)^d}\left(c_{\mathbf{k}}^{(r)}u_k^{(r)}e^{-i\,k^i x_i}+c_{\mathbf{k}}^{(r)\dagger}u_k^{(r)*}e^{i\,k^i x_i}\right),
    \label{eq:field_ladder}
\end{equation}
together with the commutation relation
\begin{equation}
    \left[c_{\mathbf{k}}^{(r)},c_{\mathbf{k}'}^{(r)\dagger}\right]=(2\pi)^{d}\delta^d(\mathbf{k}-\mathbf{k}').
    \label{eq:ladder_com}
\end{equation}
The vacuum states $|r\rangle$, defined by $c_{\mathbf{k}}^{(r)}|r\rangle=0$ for all $\mathbf{k}$, admit Gaussian wavefunctionals \cite{Akhmedov2025}. Using $\pi_\chi=\chi'$ as the canonical momentum, a direct calculation shows that the kernels of the wavefunctionals $\langle\eta,\chi|r\rangle$ in Eq.~\eqref{eq:functional} take the form
\begin{equation}
    A_{r}(\eta;\mathbf{x},\mathbf{y})=\frac{-i}{a^{2d}(\eta)}\int\frac{\dd^{d}\mathbf{k}}{(2\pi)^{d}}\,\frac{({u'_k}^{(r)})^{*}(\eta)}{(u_k^{(r)})^{*}(\eta)}\,e^{i\,k^i (x_i-y_i)}.
    \label{eq:A_using_u}
\end{equation}

Before substituting this expression into Eq.~\eqref{eq:traces_b}, we introduce the Bogoliubov transformation relating the out- and in-mode bases,
\begin{equation}
    u_k^{\mathrm{out}}(\eta)=\alpha_k\,u_k^{\mathrm{in}}(\eta) + \beta_k\,u_k^{\mathrm{in}*}(\eta).
    \label{eq:Bogoliubov}
\end{equation}
The equal-time Feynman propagator can then be expressed in terms of the in- and out-modes as
\begin{equation}
    i\,G_{\mathrm{F}}^\chi(\eta,\mathbf{x};\eta,\mathbf{y}) = \int\frac{\dd^d\mathbf{k}}{(2\pi)^d}\frac{u_k^{\mathrm{out}}(\eta)u_k^{\mathrm{in}*}(\eta)}{\alpha_k}\,e^{i\,k^i (x_i-y_i)}.
    \label{eq:Feynman_Bogoliubov}
\end{equation}
Substituting Eqs.~\eqref{eq:A_using_u} and \eqref{eq:Feynman_Bogoliubov} into Eq.~\eqref{eq:traces_b} yields
\begin{equation}
\begin{aligned}
    b_{\mathrm{i}}(\eta_{\mathrm{i}})&=\frac{V}{2}\mathrm{Im}\int\frac{\dd^d\mathbf{k}}{(2\pi)^d}\frac{\beta_k}{\alpha_k}\left(u_k^{\mathrm{in}*}(\eta_{\mathrm{i}})\right)^2\partial_{m^2}\left(\frac{({u'}_k^{\mathrm{in}})^{*}(\eta_{\mathrm{i}})}{u_k^{\mathrm{in}*}(\eta_{\mathrm{i}})}\right)\\
    b_{\mathrm{f}}(\eta_{\mathrm{f}})&=\frac{V}{2}\mathrm{Im}\int\frac{\dd^d\mathbf{k}}{(2\pi)^d}\frac{\beta_k^{*}}{\alpha_k}\left(u_k^{\mathrm{out}}(\eta_{\mathrm{f}})\right)^2\partial_{m^2}\left(\frac{{u'_k}^{\mathrm{out}}(\eta_{\mathrm{f}})}{u_k^{\mathrm{out}}(\eta_{\mathrm{f}})}\right),
\end{aligned}
\label{eq:traces_int_k}
\end{equation}
where $V=\int\dd^d\mathbf{x}$ is the comoving volume. Each boundary contribution is thus expressed as a momentum integral involving the modes defining the corresponding vacuum state and the Bogoliubov coefficients. The sum $b_{\mathrm{i}}+b_{\mathrm{f}}$ gives the exact boundary contribution to $\mathrm{Im}\,\partial_{m^2}\Gamma$. We now investigate under which conditions these contributions vanish. To this end, we make some assumptions about the behavior of the background and the choice of vacuum states.

\subsection{Sufficient conditions for vanishing boundary contributions}
\label{sec:adiabatic}
To establish sufficient conditions for the boundary contributions to vanish, we analyze the momentum integrals in Eq.~\eqref{eq:traces_int_k}. We first study their convergence and then investigate their asymptotic behavior.

When the mode functions $u_k^{\mathrm{in}}$ and $u_k^{\mathrm{out}}$ are known explicitly, the convergence of the integrals in Eq.~\eqref{eq:traces_int_k} can be investigated directly. In general, however, the modes are specified by prescribing initial data for Eq.~\eqref{eq:mode_eq}, which in turn determine the corresponding vacuum states. We prescribe the data for $u_k^{\mathrm{in}}$ at a time $\eta_{\mathrm{in}}\leq\eta_{\mathrm{i}}$ and those for $u_k^{\mathrm{out}}$ at a time $\eta_{\mathrm{out}}\geq\eta_{\mathrm{f}}$. We denote the corresponding Cauchy surfaces by $\Sigma_{\mathrm{in}}=\Sigma_{\eta_{\mathrm{in}}}$ and $\Sigma_{\mathrm{out}}=\Sigma_{\eta_{\mathrm{out}}}$, respectively. For $\eta_{\mathrm{in}}=-\infty$ or $\eta_{\mathrm{out}}=+\infty$, the corresponding data are understood to be prescribed asymptotically.

To study the convergence of the momentum integrals, we need to control the evolution of $u_k^{\mathrm{in}}$ between $\eta_{\mathrm{in}}$ and $\eta_{\mathrm{i}}$, and that of $u_k^{\mathrm{out}}$ between $\eta_{\mathrm{f}}$ and $\eta_{\mathrm{out}}$. We prescribe the initial data on $\Sigma_{\mathrm{in}}$ and $\Sigma_{\mathrm{out}}$ by matching the corresponding modes and their first derivatives to the zeroth-order positive-frequency WKB approximation $U_k$,
\begin{equation}
    \begin{aligned}
        u_{k}^{\mathrm{in}}(\eta_{\mathrm{in}})&=U_{k}(\eta_{\mathrm{in}}),
        &\qquad {u'_{k}}^{\mathrm{in}}(\eta_{\mathrm{in}})&=U_{k}'(\eta_{\mathrm{in}}),\\
        u_{k}^{\mathrm{out}}(\eta_{\mathrm{out}})&=U_{k}(\eta_{\mathrm{out}}),&\qquad {u'_{k}}^{\mathrm{out}}(\eta_{\mathrm{out}})&=U_{k}'(\eta_{\mathrm{out}}),
    \end{aligned}
    \label{eq:initial_data}
\end{equation}
where
\begin{equation}
    U_{k}(\eta)=\frac{1}{\sqrt{2\omega_k(\eta)}}e^{-i\int^{\eta}\dd\eta_1\,\omega_k(\eta_1)},
    \label{eq:WKB0_mode}
\end{equation}
up to an irrelevant constant phase. These data define $|0_{\mathrm{in}}\rangle=|\mathrm{in}\rangle$ and $|0_{\mathrm{out}}\rangle=|\mathrm{out}\rangle$ as the zeroth-order adiabatic vacua associated with $\Sigma_{\mathrm{in}}$ and $\Sigma_{\mathrm{out}}$, respectively \cite{BirrellDavies1982}. As we discuss below, the choice of zeroth-order adiabatic vacua does not preclude these states from being adiabatic vacua of higher order as well.

\begin{figure}[t]
\centering
\begin{tikzpicture}[
  x=.00369\columnwidth, y=.0036\columnwidth,
  line join=round, line cap=round
]
  \foreach \slice/\level/\factor in {in/20/.84,i/65/.95,f/145/1.06,out/194/1.17}{
    \begin{scope}[shift={(0,\level)}, scale=\factor]
      \coordinate (\slice-A) at (-88,2);
      \coordinate (\slice-B) at (81,19);
      \coordinate (\slice-C) at (89,2);
      \coordinate (\slice-D) at (-81,-14);
      \coordinate (\slice-center) at (0,0);
      \coordinate (\slice-up)     at (5,15.5);
      \coordinate (\slice-down)   at (-5,-10.5);
      \foreach \n/\xx/\yy in {1/-48/29,2/26/0,3/84/13,4/87/6,
                               5/45/-22,6/-35/4,7/-84/-8,8/-86/-2}{
        \coordinate (\slice-p\n) at (\xx,\yy);
      }
    \end{scope}
  }

  \newcommand{\CauchyBack}[1]{%
    .. controls (#1-p1) and (#1-p2) .. (#1-B)
    .. controls (#1-p3) and (#1-p4) .. (#1-C)}
  \newcommand{\CauchyFront}[1]{%
    .. controls (#1-p5) and (#1-p6) .. (#1-D)
    .. controls (#1-p7) and (#1-p8) .. (#1-A)}

  \begin{scope}
    \clip (i-A) \CauchyBack{i} -- (f-C) \CauchyFront{f} -- cycle;
    \foreach \xx in {-248,-240,...,104}{
      \draw[black!26,line width=.28pt] (\xx,0) -- ++(145,275);
    }
  \end{scope}

  \foreach \corner in {A,B,C,D}{
    \draw[dash pattern=on 0pt off 2.1pt,line width=.65pt]
      (i-\corner) -- (f-\corner);
  }
    
    \fill[white] (f-A)
    \CauchyBack{f} \CauchyFront{f} -- cycle;

  \foreach \slice in {in,i,f,out}{
    \draw[line width=.8pt] (\slice-A)
      \CauchyBack{\slice} \CauchyFront{\slice} -- cycle;
  }

  \draw[->,line width=.7pt] (f-up) to[out=133,in=-90] (out-down);
  \draw[->,line width=.7pt] (i-down) to[out=-45,in=90] (in-up);

  \begin{scope}[font=\normalsize,inner sep=0pt]
    \foreach \slice in {in,i,f,out}{
      \node[anchor=west,xshift=4.5pt]
        at (out-C |- \slice-C) {$\Sigma_{\mathrm{\slice}}$};
    }

    \foreach \slice in {in,out}{
      \node[yshift=2.5pt] at (\slice-center)
        {$|0_{\mathrm{\slice}}\rangle$};
    }

    \path (i-center) -- (f-center)
      node[midway,yshift=1pt]
      {$\displaystyle e^{i\Gamma}=\int\,\mathcal{D}\phi\,
        \Psi_{\mathrm{in}}\,\Psi_{\mathrm{out}}^{*}\,
        e^{iS_{\mathrm{fi}}}$};
  \end{scope}
\end{tikzpicture}
\caption{Cauchy surfaces for the in--out amplitude. The hatched region
between \(\Sigma_{\mathrm{i}}\) and \(\Sigma_{\mathrm{f}}\) is the domain
of the path integral. The in and out vacua are defined on
\(\Sigma_{\mathrm{in}}\) and \(\Sigma_{\mathrm{out}}\), respectively.}
\label{fig:cauchy}
\end{figure}
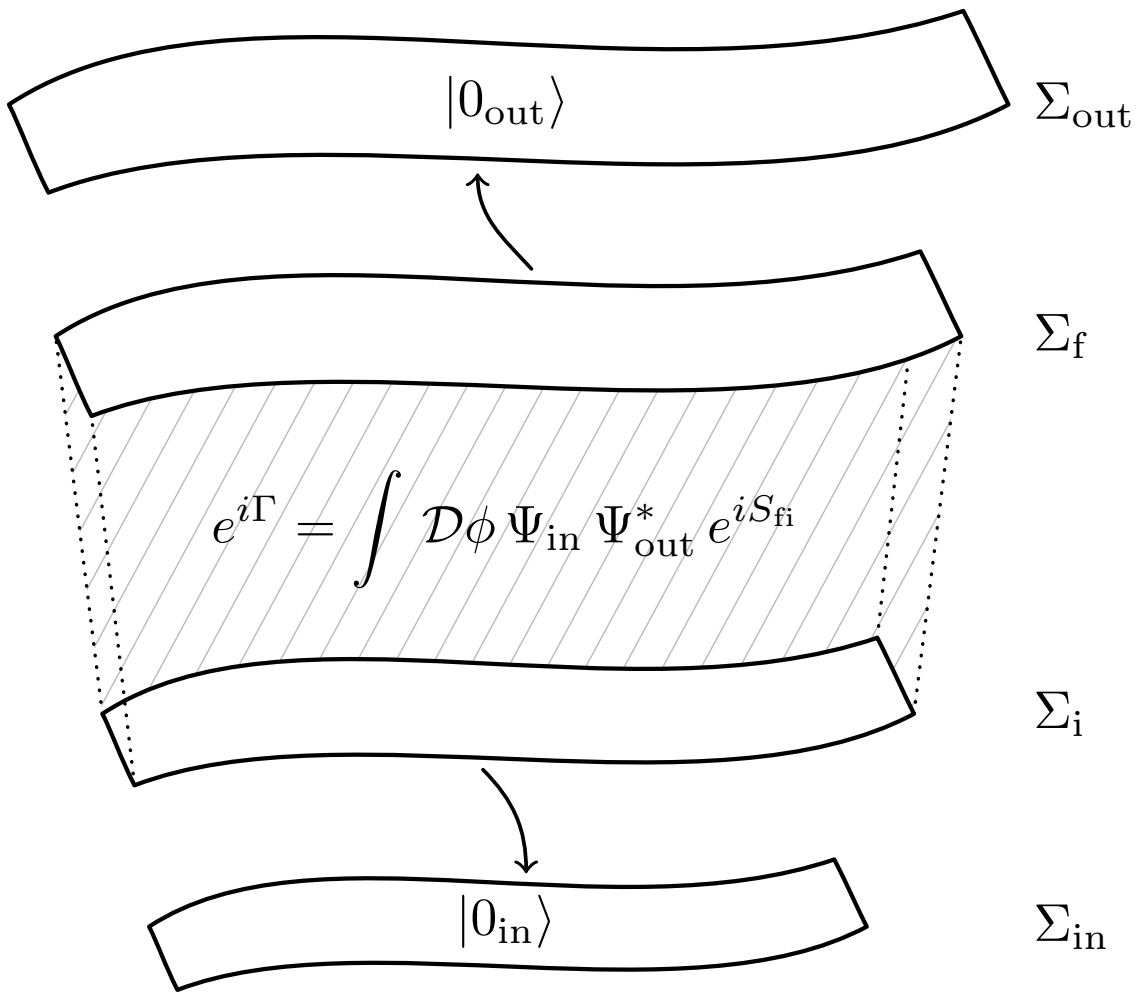

The vacuum states $|0_{\mathrm{in}}\rangle$ and $|0_{\mathrm{out}}\rangle$, specified by the data on $\Sigma_{\mathrm{in}}$ and $\Sigma_{\mathrm{out}}$, respectively, are independent of the intermediate times $\eta_{\mathrm{i}}$ and $\eta_{\mathrm{f}}$. As illustrated in Fig.~\ref{fig:cauchy}, the corresponding surfaces $\Sigma_{\mathrm{i}}$ and $\Sigma_{\mathrm{f}}$ delimit the spacetime region over which the path integral in Eq.~\eqref{eq:Z_definition} is evaluated.

Although both $\langle\partial_{m^2}S_{\mathrm{fi}}\rangle$ and the boundary contribution $B_{\mathrm{fi}}$ in Eq.~\eqref{eq:boundary_decomposition} depend on the intermediate times $\eta_{\mathrm{i}}$ and $\eta_{\mathrm{f}}$, their sum is independent of them. We are therefore free to choose these times within the intervals specified above.

We decompose each boundary contribution in Eq.~\eqref{eq:traces_int_k} into a term obtained using the zeroth-order WKB approximation and a correction accounting for the difference between the approximate and exact modes. Performing the angular integration, we obtain
\begin{equation}
    \begin{aligned}
        b_{\mathrm{i}}(\eta_{\mathrm{i}})&=\frac{V\,(4\pi)^{-d/2}}{\Gamma(d/2)}\mathrm{Im}\int_0^\infty\dd k\,k^{d-1}\frac{\beta_k}{\alpha_k}\left(K^*+\Delta K_{\mathrm{in}}\right)\\
        b_{\mathrm{f}}(\eta_{\mathrm{f}})&=\frac{V\,(4\pi)^{-d/2}}{\Gamma(d/2)}\mathrm{Im}\int_0^\infty\dd k\,k^{d-1}\frac{\beta_k^*}{\alpha_k}\left(K+\Delta K_{\mathrm{out}}\right),
    \end{aligned}
    \label{eq:traces_k_DeltaK}
\end{equation}
where $K^*$ and $\Delta K_{\mathrm{in}}$ are evaluated at $\eta_{\mathrm{i}}$, and $K$ and $\Delta K_{\mathrm{out}}$ at $\eta_{\mathrm{f}}$. Replacing the exact modes in Eq.~\eqref{eq:traces_int_k} with $U_k$ gives
\begin{equation}
    K=\left[-i\partial_{m^2}\omega_k-\frac{1}{2}\partial_{m^2}\left(\frac{\omega_k'}{\omega_k}\right)\right]U_k^2.
    \label{eq:K}
\end{equation}
The corrections $\Delta K_{\mathrm{in}}$ and $\Delta K_{\mathrm{out}}$ are given by
\begin{equation}
    \begin{aligned}
        \Delta K_{\mathrm{in}}&=(u_k^{\mathrm{in}*})^2\partial_{m^2}\left(\frac{({u'_k}^{\mathrm{in}})^*}{u_k^{\mathrm{in}*}}\right)-K^*,\\
        \Delta K_{\mathrm{out}}&=(u_k^{\mathrm{out}})^2\partial_{m^2}\left(\frac{{u'_k}^{\mathrm{out}}}{u_k^{\mathrm{out}}}\right)-K.
    \end{aligned}
    \label{eq:DeltaK_def}
\end{equation}

The decomposition in Eq.~\eqref{eq:traces_k_DeltaK} allows us to address two separate problems. First, we seek conditions that allow us to interchange the limits $\eta_{\mathrm{i}}\to\eta_{\mathrm{in}}$ and $\eta_{\mathrm{f}}\to\eta_{\mathrm{out}}$ with the momentum integrals involving $\Delta K_{\mathrm{in}}$ and $\Delta K_{\mathrm{out}}$, respectively, and show that these integrals vanish in the corresponding limits. Second, we use the explicit expression for $K$ in Eq.~\eqref{eq:K} to establish conditions under which the remaining contributions vanish in the same limits.

We begin by seeking time-independent bounds for $\Delta K_{\mathrm{in}}$ and $\Delta K_{\mathrm{out}}$ in their respective intervals,
\begin{equation}
    \begin{aligned}
        |\Delta K_{\mathrm{in}}|&\leq\epsilon_{\mathrm{in}}(k),&\eta&\in(\eta_{\mathrm{in}},\eta_{\mathrm{i}}),\\
        |\Delta K_{\mathrm{out}}|&\leq\epsilon_{\mathrm{out}}(k),&\eta&\in(\eta_{\mathrm{f}},\eta_{\mathrm{out}}).
    \end{aligned}
    \label{eq:epsilon_inout}
\end{equation}
We also require that, for each $k>0$,
\begin{equation}
    \begin{aligned}
        \lim_{\eta\to\eta_{\mathrm{in}}}\Delta K_{\mathrm{in}}(\eta)&=0,\\
        \lim_{\eta\to\eta_{\mathrm{out}}}\Delta K_{\mathrm{out}}(\eta)&=0.
    \end{aligned}
    \label{eq:DeltaK_limits}
\end{equation}
We refer to these conditions, together with the existence of the bounds in Eq.~\eqref{eq:epsilon_inout}, as H1.

We now present sufficient conditions for H1 to hold with bounds independent of $k$. For simplicity, we consider only the final boundary contribution $b_{\mathrm{f}}(\eta_{\mathrm{f}})$, since the treatment of $b_{\mathrm{i}}(\eta_{\mathrm{i}})$ is analogous. We assume that $\omega_k^2$ is strictly positive and of class $\mathcal{C}^3$ in $(\eta_{\mathrm{f}},\eta_{\mathrm{out}})$. Positivity is required only in the corresponding asymptotic regions, not throughout the intermediate evolution. We also assume that the exact modes and their first time derivatives are differentiable with respect to $m^2$.

Theorem~2.2 of Ref.~\cite{Olver}, Chap.~6, provides bounds on the error in the zeroth-order WKB approximation to the exact modes. In Appendix~\ref{app:Olver}, we extend this analysis to the derivatives of the error with respect to $m^2$ and obtain a bound for $\Delta K_{\mathrm{out}}$. To state the resulting conditions, we define
\begin{equation}
    \delta_k(\eta)=\int_{\eta}^{\eta_{\mathrm{out}}}\dd\eta_1\left|r_k(\eta_1)\right|,\quad r_k=\frac{3}{4}\frac{(\omega'_k)^2}{\omega_k^3}-\frac{1}{2}\frac{\omega_k''}{\omega_k^2}.
    \label{eq:tilde_delta1}
\end{equation}

For some $k_0\geq0$, we require the following conditions to hold for all $m^2$ in a neighborhood of the value under consideration, with common integrable majorants in the first two conditions.
\begin{enumerate}
    \item\label{item1} The functions
    \begin{equation}
        \sup_{k\geq k_0}|r_k(\eta)|\quad\text{and}\quad\sup_{k\geq k_0}|\partial_{m^2}r_k(\eta)|
        \label{eq:sup_k}
    \end{equation}
    are integrable over $(\eta_{\mathrm{f}},\eta_{\mathrm{out}})$.
    \item\label{item2} The integral
    \begin{multline}
        \int_{\eta_{\mathrm{f}}}^{\eta_{\mathrm{out}}}\dd\eta_1 \sup_{k\geq k_0}\Bigg[|\partial_{m^2}\omega_k(\eta_1)|\Bigg.\\
        \Bigg.\times\int_{\eta_1}^{\eta_{\mathrm{out}}}\dd\eta_2 \left(\left|\left(\frac{r_k(\eta_2)}{\omega_k(\eta_2)}\right)'\right|+\left|\delta_k(\eta_2) r_k(\eta_2)\right|\right)\Bigg]
    \end{multline}
    converges.
    \item\label{item3} The squared effective mass satisfies
    \begin{equation}
        m^2+(\xi-\xi_D)R(\eta)\geq M^2>0
        \label{eq:possitive_mass}
    \end{equation}
    for all $\eta\in(\eta_{\mathrm{f}},\eta_{\mathrm{out}})$, where $M^2$ is independent of $\eta$ and $m^2$. This condition can be omitted if $r_k$ vanishes identically on $(\eta_{\mathrm{f}},\eta_{\mathrm{out}})$ for all $k\geq k_0$ and all $m^2$ in the same neighborhood.
\end{enumerate}
In practice, the large-$k$ behavior of the relevant functions facilitates the estimation of the suprema in items~\ref{item1} and~\ref{item2}, leaving the convergence of the resulting integrals over conformal time to be checked.

Under these assumptions, Corollary~\ref{app:DeltaK} of Appendix~\ref{app:Olver} guarantees the existence of a $k$-independent function $\epsilon_{\mathrm{out},k_0}(\eta)$ such that
\begin{equation}
    |\Delta K_{\mathrm{out}}(\eta)|\leq\epsilon_{\mathrm{out},k_0}(\eta),\quad\forall k\geq k_0
    \label{eq:epsilon0}
\end{equation}
for all $\eta\in(\eta_{\mathrm{f}},\eta_{\mathrm{out}})$, with
\begin{equation}
    \lim_{\eta\to\eta_{\mathrm{out}}}\epsilon_{\mathrm{out},k_0}(\eta)=0.
\end{equation}

If the conditions in items~\ref{item1}--\ref{item3} hold for $k_0=0$, we can take $\epsilon_{\mathrm{out}}$ in Eq.~\eqref{eq:epsilon_inout} to be the supremum of $\epsilon_{\mathrm{out},0}(\eta)$ over $(\eta_{\mathrm{f}},\eta_{\mathrm{out}})$, thus verifying H1 at the final boundary with a $k$-independent bound. However, the method presented in Appendix~\ref{app:Olver} is only one possible way of verifying H1. Since the WKB approximation generally improves at large momenta, it may be convenient to apply this method for sufficiently large $k_0$ and use other methods for $k<k_0$.

So far, we have specified the boundary states by the zeroth-order WKB data in Eqs.~\eqref{eq:initial_data} and \eqref{eq:WKB0_mode}. However, the ultraviolet behavior required of physically admissible states motivates us to consider higher-order adiabatic vacua~\cite{Mottola2000}, defined by prescribing boundary data at $\eta_{\mathrm{in}}$ and $\eta_{\mathrm{out}}$ using the WKB modes
\begin{equation}
    U_k^{(N)}(\eta)=\frac{1}{\sqrt{2W_k^{(N)}(\eta)}} e^{-i\int^\eta\dd\eta_1\,W_k^{(N)}(\eta_1)},
    \label{eq:WKBN_mode}
\end{equation}
where $W_k^{(N)}$ is the WKB frequency of adiabatic order $N$, assumed to be real and positive near the corresponding endpoint. The resulting vacuum state coincides with its zeroth-order counterpart if, for each $k$ and all $m^2$ in a neighborhood of the value under consideration,
\begin{equation}
\begin{aligned}
    \lim_{\eta\to\eta_{\mathrm{in},\mathrm{out}}}\frac{W_k^{(N)}}{\omega_k}&=1,\\
    \lim_{\eta\to\eta_{\mathrm{in},\mathrm{out}}}\frac{1}{\omega_k}
    \left(\frac{{W_k^{(N)}}'}{W_k^{(N)}}
    -\frac{\omega_k'}{\omega_k}\right)&=0.
\end{aligned}
\label{eq:WKB_compatibility}
\end{equation}
Under these conditions, the results obtained above for $\Delta K_{\mathrm{in}}$ and $\Delta K_{\mathrm{out}}$ remain valid for adiabatic vacua of order $N$.

The convergence of the momentum integrals involving $\Delta K_{\mathrm{in}}$ and $\Delta K_{\mathrm{out}}$ in Eq.~\eqref{eq:traces_k_DeltaK} also depends on the Bogoliubov coefficients and the radial integration measure. In addition to H1, we require that
\begin{equation}
    \begin{aligned}
        \int_0^\infty\dd k\,k^{d-1}\left|\frac{\beta_k}{\alpha_k}\right|\epsilon_{\mathrm{in}}(k)&<\infty,\\
        \int_0^\infty\dd k\,k^{d-1}\left|\frac{\beta_k}{\alpha_k}\right|\epsilon_{\mathrm{out}}(k)&<\infty.
    \end{aligned}
    \label{eq:epsilon_integral}
\end{equation}
We refer to this condition as H2. Under hypotheses H1 and H2, the dominated convergence theorem allows us to interchange the limits in Eq.~\eqref{eq:DeltaK_limits} with the momentum integrals, yielding
\begin{equation}
    \begin{aligned}
        \lim_{\eta_{\mathrm{i}}\to\eta_{\mathrm{in}}}&\int_0^\infty\dd k\,k^{d-1}\frac{\beta_k}{\alpha_k}\Delta K_{\mathrm{in}}(\eta_{\mathrm{i}}) =0,\\
        \lim_{\eta_{\mathrm{f}}\to\eta_{\mathrm{out}}}&\int_0^\infty\dd k\,k^{d-1}\frac{\beta_k^*}{\alpha_k}\Delta K_{\mathrm{out}}(\eta_{\mathrm{f}}) =0.
    \end{aligned}
    \label{eq:DeltaK_limit}
\end{equation}

A special case arises when the bounds $\epsilon_{\mathrm{in}}$ and $\epsilon_{\mathrm{out}}$ are independent of $k$, since the convergence of the integrals in Eq.~\eqref{eq:epsilon_integral} is then controlled by the ultraviolet behavior of the Bogoliubov coefficients. In particular, if
\begin{equation}
    \lim_{k\to\infty} k^{d+h}\left|\frac{\beta_k}{\alpha_k}\right|=0
    \label{eq:Bogoliubov_fall}
\end{equation}
for some $h>0$, then the corresponding integrals converge. This condition is automatically satisfied if the Cauchy data defining both vacuum states agree with the adiabatic expansion through order $2\lfloor D/2\rfloor$, as required to reproduce the Hadamard singularity structure relevant for the renormalization of the stress-energy tensor. Indeed, following the argument of Ref.~\cite{Mazzitelli1987}, agreement through adiabatic order $N$ implies $|\beta_k/\alpha_k|=\mathcal{O}(k^{-N-1})$.

It remains to analyze the contributions arising from the zeroth-order WKB approximation, for which we have the explicit expression in Eq.~\eqref{eq:K}. For simplicity, we again focus on the final contribution, since the treatment of the initial one is analogous. We seek conditions under which the following integral vanishes as $\eta_{\mathrm{f}}\to\eta_{\mathrm{out}}$,
\begin{equation}
    \int_{0}^{\infty}\dd k\,k^{d-1}\frac{\beta_k^{*}}{\alpha_k}K(\eta_{\mathrm{f}}) = \int_{0}^{\infty}\dd k\,F(\eta_{\mathrm{f}},k)\,e^{-2i\int^{\eta_{\mathrm{f}}}\dd\eta\,\omega_k},
    \label{eq:oscillatory}
\end{equation}
where
\begin{equation}
    F = -\frac{\beta_k^{*}}{\alpha_k}k^{d-1}\left[i\partial_{m^2}\omega_k+\frac{1}{2}\partial_{m^2}\left(\frac{\omega_k'}{\omega_k}\right)\right]\frac{1}{2\omega_k}.
    \label{eq:oscillatory_F}
\end{equation}
To exploit the oscillatory behavior of the integrand, we use a generalization of van der Corput's lemma~\cite{Stein1993}, which we prove in Appendix~\ref{appendix}.

To apply Theorem~\ref{app:theorem_VdC} of Appendix~\ref{appendix} to Eq.~\eqref{eq:oscillatory}, we assume that $F(\eta,k)$ is continuous in $k$ for $k>0$ and has a finite pointwise limit
\begin{equation}
    \lim_{\eta\to\eta_{\mathrm{out}}} F(\eta,k)=F_{\mathrm{out}}(k),
    \label{eq:VdC_puntual_limit}
\end{equation}
defining a continuous function $F_{\mathrm{out}}$ on $(0,\infty)$. We also require a time-independent integrable majorant for $F$ in the interval $(\eta_{\mathrm{f}},\eta_{\mathrm{out}})$,
\begin{equation}
    \exists F_0(k) : |F(\eta,k)|\leq F_0(k)\,,\qquad\int_0^{\infty}\dd k\, F_0(k)<\infty.
    \label{eq:VdC_majorant}
\end{equation}
We remark that these requirements do not follow automatically from H1 and H2. In particular, the ultraviolet decay of the Bogoliubov coefficients does not guarantee the infrared convergence of the integral in Eq.~\eqref{eq:VdC_majorant}.

Under these assumptions, Theorem~\ref{app:theorem_VdC} implies that the integral in Eq.~\eqref{eq:oscillatory} tends to zero as $\eta_{\mathrm{f}}\to\eta_{\mathrm{out}}$, provided that the squared effective mass satisfies Eq.~\eqref{eq:possitive_mass} in $(\eta_{\mathrm{f}},\eta_{\mathrm{out}})$ and
\begin{equation}
    \partial_k\int^{\eta_{\mathrm{f}}}\dd\eta\,\omega_k= k\int^{\eta_{\mathrm{f}}}\frac{\dd\eta}{\omega_k}\xrightarrow[\eta_{\mathrm{f}}\to\eta_{\mathrm{out}}]{}\infty,
    \label{eq:divergent_phase}
\end{equation}
for every $k>0$. Indeed, the positivity of the squared effective mass ensures that $k/\omega_k$ increases with $k$, so that the phase derivative is monotone in $k$, as required by Theorem~\ref{app:theorem_VdC}. As the magnitude of the phase derivative grows, the integrand in Eq.~\eqref{eq:oscillatory} oscillates increasingly rapidly in $k$. These oscillations drive the integral to zero. We refer to the above conditions, together with their counterparts at the initial boundary, collectively as H3$_k$.

There is, however, a particular case in which we can dispense with the conditions on the phase. Indeed, if Eqs.~\eqref{eq:VdC_puntual_limit} and \eqref{eq:VdC_majorant} hold and $F_{\mathrm{out}}=0$, Corollary~\ref{app:corollary_VdC} implies that the integral in Eq.~\eqref{eq:oscillatory} tends to zero as $\eta_{\mathrm{f}}\to\eta_{\mathrm{out}}$. In this case, we also say that H3$_k$ is satisfied.

Under hypotheses H1, H2, and H3$_k$, the boundary contributions to $\mathrm{Im}\,\partial_{m^2}\Gamma$ vanish as $\eta_{\mathrm{i}}\to\eta_{\mathrm{in}}$ and $\eta_{\mathrm{f}}\to\eta_{\mathrm{out}}$. Substituting Eq.~\eqref{eq:Feynman_integral_chi} into Eq.~\eqref{eq:boundary_decomposition} then gives
\begin{equation}
    \mathrm{Im}\,\partial_{m^2}\Gamma= -\frac{1}{2}\int_{\eta_{\mathrm{in}}}^{\eta_{\mathrm{out}}}\dd\eta\,a^2(\eta)\int\dd^d\mathbf{x}\, \mathrm{Re}\,G_{\mathrm{F}}^\chi(x;x).
    \label{eq:vanished}
\end{equation}
Integrating this expression with respect to $m^2$ determines the imaginary part of the effective action up to a mass-independent additive constant.

In practice, however, the divergent-phase condition in Eq.~\eqref{eq:divergent_phase} is rather restrictive. Indeed, the positivity of the squared effective mass implies that $k/\omega_k<1$, so that the integral in Eq.~\eqref{eq:divergent_phase} can diverge only if $\eta_{\mathrm{out}}=\infty$. An analogous argument at the initial boundary requires $\eta_{\mathrm{in}}=-\infty$.

An alternative to H3$_k$ is to apply Theorem~\ref{app:theorem_VdC} to the integral over $m^2$. Consider the interval between two finite, nonnegative masses $m_{\mathrm{ref}}$ and $m$. We further assume that the integrals in Eq.~\eqref{eq:epsilon_integral} remain finite after integration over $m^2$ on this interval. The dominated convergence theorem then allows us to take the limits in Eq.~\eqref{eq:DeltaK_limit} under the mass integral. If the integrand in Eq.~\eqref{eq:oscillatory} admits a majorant integrable in $k$ and independent of both $\eta$ and $m^2$, we can interchange the momentum and mass integrals and take the temporal limit inside the momentum integral, provided that the following limit exists for each $k>0$,
\begin{equation}
    \int_{0}^{\infty}\dd k\lim_{\eta_{\mathrm{f}}\to\eta_{\mathrm{out}}}\left[\int_{m_{\mathrm{ref}}^2}^{m^2}\dd \widetilde{m}^2\,F(\eta_{\mathrm{f}},k,\widetilde{m}^2)\,e^{-2i\int^{\eta_{\mathrm{f}}}\dd\eta\,\omega_k}\right],
    \label{eq:oscillatory_m}
\end{equation}
where $F$ is defined in Eq.~\eqref{eq:oscillatory_F}, with its dependence on $\widetilde{m}^2$ made explicit. For each $k>0$, we assume that $F$ is continuous in $\widetilde{m}^2$ and admits the finite pointwise limit in Eq.~\eqref{eq:VdC_puntual_limit}, also continuous in $\widetilde{m}^2$. Theorem~\ref{app:theorem_VdC} then implies that the integral over $\widetilde{m}^2$ vanishes in the limit $\eta_{\mathrm{f}}\to\eta_{\mathrm{out}}$ if
\begin{equation}
    \partial_{\widetilde{m}^2}\int^{\eta_{\mathrm{f}}}\dd\eta\,\omega_k = \int^{\eta_{\mathrm{f}}}\dd\eta\,\frac{a^2(\eta)}{2\omega_k(\eta)}\xrightarrow[\eta_{\mathrm{f}}\to\eta_{\mathrm{out}}]{}\infty
    \label{eq:divergent_phase_m}
\end{equation}
for every $\widetilde{m}$ strictly between $m_{\mathrm{ref}}$ and $m$. In this case, the monotonicity of the phase derivative follows from the fact that $a^2/(2\omega_k)$ decreases with $\widetilde{m}^2$, without requiring the strict positivity of the squared effective mass. We refer to these conditions, together with their counterparts for the initial boundary contribution, collectively as H3$_{m^2}$.

One advantage of integrating over $\widetilde{m}^2$ is that the condition in Eq.~\eqref{eq:divergent_phase_m} can hold even when $\eta_{\mathrm{out}}$ is finite, so that this method also applies to spacetimes for which Eq.~\eqref{eq:divergent_phase} fails. We discuss this in more detail in Sec.~\ref{subsec:power-law}.

Once the mass-integrated contributions from both boundaries vanish, Eq.~\eqref{eq:boundary_decomposition} yields
\begin{multline}
    \mathrm{Im}\,\Gamma(m) - \mathrm{Im}\,\Gamma(m_{\mathrm{ref}}) = -\frac{1}{2}\lim_{\substack{\eta_{\mathrm{i}}\to\eta_{\mathrm{in}}\\ \eta_{\mathrm{f}}\to\eta_{\mathrm{out}}}}\\
    \int_{m_{\mathrm{ref}}^2}^{m^2}\dd \widetilde{m}^2\int_{\eta_{\mathrm{i}}}^{\eta_{\mathrm{f}}}\dd\eta\,a^2(\eta)\int\dd^d\mathbf{x}\, \mathrm{Re}\,G_{\mathrm{F}}^\chi(x;x;\widetilde{m}).
    \label{eq:vanished_m}
\end{multline}

If the imaginary part of the effective action is known at some reference mass $m_{\mathrm{ref}}$, Eq.~\eqref{eq:vanished_m} allows us to determine it at any other mass $m$ for which the above conditions hold. For instance, in a conformally coupled theory, the massless field is conformally invariant and hence $\mathrm{Im}\,\Gamma(0)=0$, providing a natural reference point. Alternatively, if $\mathrm{Im}\,\Gamma(m_{\mathrm{ref}})\to 0$ as $m_{\mathrm{ref}}\to\infty$, one can take this limit in Eq.~\eqref{eq:vanished_m}.

We conclude this section by summarizing the sufficient conditions for the boundary contributions to vanish.
\begin{itemize}
\item[H1.] \textit{Asymptotic adiabatic regime.}\\
We take the boundary states to be the adiabatic vacua defined by imposing zeroth-order WKB data on $\Sigma_{\mathrm{in}}$ and $\Sigma_{\mathrm{out}}$. We require that the corrections $\Delta K_{\mathrm{in}}$ and $\Delta K_{\mathrm{out}}$ admit time-independent bounds and vanish at the corresponding asymptotic endpoints, as specified in Eqs.~\eqref{eq:epsilon_inout} and \eqref{eq:DeltaK_limits}. Sufficient conditions for H1 to hold with $k$-independent bounds are given in items~\ref{item1}--\ref{item3}.

\item[H2.] \textit{Ultraviolet decay of the Bogoliubov coefficients.}\\
We require that the Bogoliubov ratio $|\beta_k/\alpha_k|$ and the bounds obtained in H1 ensure the convergence of the momentum integrals in Eq.~\eqref{eq:epsilon_integral}. When these bounds are independent of $k$, a sufficient condition is that $|\beta_k/\alpha_k|$ decay sufficiently rapidly at large comoving momenta, as specified in Eq.~\eqref{eq:Bogoliubov_fall}.

\item[H3$_k$.] \textit{Oscillations in $k$.}\\
As $\eta_{\mathrm{i}}\to\eta_{\mathrm{in}}$ and $\eta_{\mathrm{f}}\to\eta_{\mathrm{out}}$, modes with nearby comoving momenta accumulate increasingly large relative phases. Under the conditions in Eqs.~\eqref{eq:possitive_mass} and \eqref{eq:VdC_puntual_limit}--\eqref{eq:divergent_phase}, together with their counterparts at the initial boundary, we apply a generalization of van der Corput's lemma to the momentum integrals to show that they tend to zero. The conditions on the phase can be dropped at either boundary if the corresponding amplitude tends to zero.

\item[H3$_{m^2}$.] \textit{Oscillations in $m^2$.}\\
Here we apply the same result to the integral over $m^2$ in Eq.~\eqref{eq:oscillatory_m}. We require the corresponding conditions on the amplitude and the divergence of the phase derivative in Eq.~\eqref{eq:divergent_phase_m}. The latter condition can be satisfied in a broader class of spacetimes, including those with finite conformal-time endpoints.
\end{itemize}

When H1 and H2 hold and the momentum criterion H3$_k$ applies at both boundaries, Eq.~\eqref{eq:vanished} gives $\mathrm{Im}\,\partial_{m^2}\Gamma$ directly in terms of the Feynman propagator. When the mass criterion H3$_{m^2}$ applies at both boundaries, the result takes the mass-integrated form given in Eq.~\eqref{eq:vanished_m}. The latter relation also applies in mixed cases, with the H3$_k$ criterion at the initial boundary and the H3$_{m^2}$ criterion at the final boundary, or vice versa. In mixed cases, we impose the same integrability requirement on the majorant in Eq.~\eqref{eq:VdC_majorant} at the boundary where H3$_k$ applies. We refer to both H3$_k$ and H3$_{m^2}$ generically as H3.

\section{Examples}
\label{sec:examples}
In this section, we examine whether the boundary contributions to $\mathrm{Im}\,\partial_{m^2}\Gamma$ vanish, either at fixed mass or after integration over $m^2$, in some cosmological scenarios. For each scenario, we check whether the hypotheses of Sec.~\ref{sec:FLRW} are satisfied.

\subsection{Asymptotically static backgrounds}
\label{subsec:static-examples}
In this example, we consider a bounded scale factor $a(\eta)$ tending to nonzero constants $a_{\mathrm{in}}$ and $a_{\mathrm{out}}$ as $\eta\to-\infty$ and $\eta\to\infty$, respectively. We assume $m^2>0$ and begin by seeking sufficient conditions on $a(\eta)$ for H1 to hold, using the criteria presented in items~\ref{item1}--\ref{item3}. To examine the convergence of the integrals in item~\ref{item1}, we note that
\begin{equation}
    \sup_{k\geq 0}|r_k(\eta)|\leq \frac{5(\mu')^2+4\mu|\mu''|}{16\mu^{5/2}},
    \label{eq:example_const_1}
\end{equation}
and
\begin{multline}
    \sup_{k\geq0}|\partial_{m^2}r_k| \leq \frac{|(a^2)''|}{4\mu^{3/2}}\\
    +\frac{4\mu|5\mu'(a^2)'+3a^2\mu''|+25a^2(\mu')^2}{32\mu^{7/2}},
    \label{eq:example_const_2}
\end{multline}
where $\mu=a^2[m^2+(\xi-\xi_D)R]$ is assumed to be positive. Since $R$ involves up to two time derivatives of $a$, if the first two derivatives of $a$ vanish as $|\eta|\to\infty$, then the squared effective mass tends to $m^2$, satisfying item~\ref{item3}, and $\mu$ remains uniformly separated from zero near both endpoints. Therefore, the suprema in Eqs.~\eqref{eq:example_const_1} and \eqref{eq:example_const_2} admit common integrable majorants if the first four derivatives of $a(\eta)$ are continuous and decay sufficiently fast as $|\eta|\to\infty$. A similar analysis of item~\ref{item2} shows that a sufficient condition for both items~\ref{item1} and~\ref{item2} to hold is
\begin{equation}
    \lim_{|\eta|\to\infty}\left(|\eta|^{2+q}\,\frac{\dd^n a}{\dd\eta^n}\right)=0
    \label{eq:example_H1}
\end{equation}
for some $q>0$ and $n=1,\dots,5$. Therefore, under these assumptions, together with $a\in\mathcal{C}^{5}(\mathbb{R})$, H1 holds.

Hypothesis H2 involves studying the large-momentum behavior of the Bogoliubov coefficients. The following method is presented in Ref.~\cite{Fulling1979}. Since $\mu$ is bounded, $\omega_k^2$ is positive for all $\eta$ and sufficiently large $k$. We write
\begin{equation}
    u_k^{\mathrm{in}}=U_k(1+\varepsilon_k^{\mathrm{in}}),\quad u_k^{\mathrm{out}}=U_k(1+\varepsilon_k^{\mathrm{out}}),
    \label{eq:example_Olver_dec}
\end{equation}
and apply Theorem~\ref{app:Olver_theorem} of Appendix~\ref{app:Olver} with $g=0$ to the in and out mode functions with reference points at $\eta_{\mathrm{in}}$ and $\eta_{\mathrm{out}}$, respectively. Under the assumptions of this example, the integral
\begin{equation}
    \delta_k^{\mathrm{out}}(\eta)=\int_{\eta}^{\infty}\dd\eta_1\left|r_k(\eta_1)\right|
    \label{eq:example_delta}
\end{equation}
converges for all $\eta$ and is $\mathcal{O}(k^{-3})$ uniformly in $\eta$, with $r_k$ defined in Eq.~\eqref{eq:tilde_delta1}. It then follows from Eq.~\eqref{app:Olver_bounds} that
\begin{equation}
    \frac{\left|\varepsilon'_k{}^{\mathrm{out}}(\eta)\right|}{\omega_k(\eta)}=\mathcal{O}(k^{-3})
\end{equation}
uniformly in $\eta$. On the other hand, substituting the decomposition in Eq.~\eqref{eq:example_Olver_dec} into the Bogoliubov relation in Eq.~\eqref{eq:Bogoliubov} and differentiating with respect to $\eta$ yields
\begin{equation}
    \frac{\varepsilon'_k{}^{\mathrm{out}}}{2i\omega_k} = \alpha_k\frac{\varepsilon'_k{}^{\mathrm{in}}}{2i\omega_k} +\beta_k\frac{U_k^*}{U_k} \left(1+\varepsilon_k^{\mathrm{in}*} + \frac{\varepsilon'_k{}^{\mathrm{in}*}}{2i\omega_k} \right).
\end{equation}
By Eq.~\eqref{app:Olver_bounds}, $\varepsilon_k^{\mathrm{in}}$ and $\varepsilon'_k{}^{\mathrm{in}}/\omega_k$ tend to zero as $\eta\to-\infty$. Taking the absolute value of both sides and then the limit $\eta\to-\infty$ yields
\begin{equation}
    |\beta_k|=\lim_{\eta\to-\infty}\left|\frac{\varepsilon'_k{}^{\mathrm{out}}}{2\omega_k}\right|=\mathcal{O}(k^{-3}).
    \label{eq:example_beta0}
\end{equation}

The large-$k$ behavior of $|\beta_k|$ in Eq.~\eqref{eq:example_beta0} is sufficient to establish H2 only for spacetime dimensions $D\leq3$. However, this estimate can be improved by applying Theorem~\ref{app:Olver_theorem} to successive orders of the WKB approximation. Each iteration requires controlling the integrability of two additional derivatives of $a(\eta)$ and improves the decay of $|\beta_k|$ by two powers of $k^{-1}$. At each order, Lemma~\ref{app:improved_bound} allows us to gain one additional power of $k^{-1}$ by controlling one more derivative of $a(\eta)$. Indeed, if
\begin{equation}
    \lim_{|\eta|\to\infty}\left(|\eta|^{1+q}\,\frac{\dd^n a}{\dd\eta^n}\right)=0
    \label{eq:example_H2}
\end{equation}
for some $q>0$, $n=1,\dots,N$ and $a\in\mathcal{C}^{N}(\mathbb{R})$, then
\begin{equation}
    |\beta_k|=\mathcal{O}(k^{-N+1})
\end{equation}
for $N\geq4$. Therefore, H2 is satisfied in $D$ dimensions if the condition in Eq.~\eqref{eq:example_H2} holds for $n=1,\dots,D+1$ and $a\in\mathcal{C}^{D+1}(\mathbb{R})$. In particular, for $D=4$, H2 is already satisfied under the conditions imposed above to ensure H1.

Finally, the conditions imposed above to ensure H1 and H2 also guarantee H3$_k$. Indeed, for the final boundary, the function $F(\eta,k)$ in Eq.~\eqref{eq:oscillatory_F} is continuous in $k>0$ and has the pointwise limit
\begin{equation}
    \lim_{\eta\to\infty}F(\eta,k) = -\frac{i}{4}\frac{\beta_k^*}{\alpha_k}\, k^{d-1} \frac{a_{\mathrm{out}}^2}{k^2+m^2a_{\mathrm{out}}^2},
\end{equation}
which is also continuous in $k>0$. Moreover, $|F(\eta,k)|$ admits a time-independent majorant $F_0(k)$ due to the regularity of $a(\eta)$ and its derivatives. The large-momentum behavior of this majorant is
\begin{equation}
    F_0(k)=\mathcal{O}\left(k^{d-3}\left|\frac{\beta_k}{\alpha_k}\right|\right),
\end{equation}
so H2 ensures ultraviolet convergence, while infrared convergence follows from the uniform lower bound on the squared effective mass and $|\beta_k/\alpha_k|\leq1$. Thus, Eq.~\eqref{eq:VdC_majorant} is satisfied. The divergence of the phase derivative in Eq.~\eqref{eq:divergent_phase} is also guaranteed since $a(\eta)\to a_{\mathrm{out}}\neq0$. The analysis at the initial boundary is analogous.

In summary, for $D\leq4$, Eq.~\eqref{eq:example_H1} for $n=1,\dots,5$, together with $a\in\mathcal{C}^{5}(\mathbb{R})$, ensures that the boundary contributions to $\mathrm{Im}\,\partial_{m^2}\Gamma$ vanish. For $D\geq5$, it suffices to require additionally that Eq.~\eqref{eq:example_H2} hold for $n=6,\dots,D+1$ and that $a\in\mathcal{C}^{D+1}(\mathbb{R})$. Therefore, we have shown that, under these conditions, the $m^2$-derivative of  the imaginary part of the effective action is fully determined by the coincidence limit of the Feynman propagator, as expressed in Eq.~\eqref{eq:vanished}.

\subsection{Power-law FLRW cosmologies}
\label{subsec:power-law}

We consider a four-dimensional, spatially flat FLRW universe with scale factor $a(t)=t^{\alpha}$, where $\alpha\in\mathbb{R}\smallsetminus\{0\}$ and $t>0$ is the cosmological time. This spacetime has a curvature singularity at $t=0$. In conformal coordinates, the metric takes the form of Eq.~\eqref{eq:FLRW_metric}, with
\begin{equation}
    a(\eta)=
    \begin{cases}
        \left[(1-\alpha)\eta\right]^{\frac{\alpha}{1-\alpha}},
            &\alpha\neq1,\\
        e^{\eta},&\alpha=1.
    \end{cases}
\end{equation}
The conformal-time interval is
\begin{equation}
    \eta\in
    \begin{cases}
        (0,\infty),&\alpha<1,\\
        (-\infty,\infty),&\alpha=1,\\
        (-\infty,0),&\alpha>1.
    \end{cases}
\end{equation}
The lower and upper endpoints correspond to $t\to0^+$ and $t\to\infty$, respectively. We choose $\eta_{\mathrm{in}}$ and $\eta_{\mathrm{out}}$ as the corresponding endpoints in each case. To simplify the analysis, we restrict ourselves to $m\neq 0$.

First, we consider the case $\alpha<1$, for which $\eta_{\mathrm{in}}=0$ and $\eta_{\mathrm{out}}=\infty$. The case $\alpha=1/2$ is special since the Ricci scalar vanishes identically. We assume $\alpha(2\alpha-1)(\xi-1/6)\geq0$ to ensure that $\omega_k^2>0$ throughout the time interval.

For the endpoint $\eta_{\mathrm{out}}$, taking $\eta_{\mathrm{f}}$ sufficiently large, the three criteria in items~\ref{item1}--\ref{item3} are satisfied for $k_0=0$ and any $\xi$. Then, H1 is also satisfied there for any value of $\alpha<1$ with an $\epsilon_{\mathrm{out}}$ independent of $k$. However, the criteria in items~\ref{item1}--\ref{item3} do not remain valid at the lower endpoint $\eta_{\mathrm{in}}$ in general.

Verifying H1 at the lower endpoint $\eta_{\mathrm{in}}$ demands finding a time-independent bound for $\Delta K_{\mathrm{in}}$, as required by Eq.~\eqref{eq:epsilon_inout}, and showing that $\Delta K_{\mathrm{in}}$ vanishes as $\eta\to0^+$. To this end, we use the exact mode equation to show that
\begin{equation}
    \frac{\dd}{\dd\eta}\left(|u^{\mathrm{in}}_k|^2+\frac{|{u'_k}^{\mathrm{in}}|^2}{\omega_k^2}\right)=-\frac{2\omega'_k}{\omega_k^3}|{u'_k}^{\mathrm{in}}|^2.
    \label{eq:example_negative_derivative}
\end{equation}
To ensure that $\omega_k'>0$ for all $\eta>0$, we assume that
\begin{equation}
    \frac{1}{3}<\alpha<1,\quad\text{and}\quad \left(\xi=\frac{1}{6}\quad\text{or}\quad\alpha=\frac{1}{2}\right).
    \label{eq:example_alpha<1}
\end{equation}
Thus, the derivative in Eq.~\eqref{eq:example_negative_derivative} is nonpositive, and for all $\eta\geq0$ and $k>0$ we obtain the time-independent bound
\begin{equation}
    |u^{\mathrm{in}}_k(\eta)|^2\leq|u^{\mathrm{in}}_k(0)|^2+\frac{|{u'_k}^{\mathrm{in}}(0)|^2}{\omega_k^2(0)}=\frac{1}{k}.
    \label{eq:example_mode_bound}
\end{equation}
Then, from Eq.~\eqref{eq:DeltaK_def} and the mode equation it follows that
\begin{equation}
    \frac{\dd}{\dd\eta}\left(K^*+\Delta K_{\mathrm{in}}\right) = -a^2(\eta)(u_k^{\mathrm{in}*}(\eta))^2,
    \label{eq:example_K+DeltaK}
\end{equation}
and integrating this expression between $\eta_{\mathrm{in}}=0$ and $\eta$, we obtain
\begin{equation}
    |\Delta K_{\mathrm{in}}(\eta)|\leq\int_0^{\eta}\dd\eta_1 a^{2}(\eta_1)|u_k^{\mathrm{in}}(\eta_1)|^2 + |K(\eta)|.
    \label{eq:example_DeltaK_bound}
\end{equation}
The integral is bounded using Eq.~\eqref{eq:example_mode_bound}, while the remaining term satisfies
\begin{equation}
    |K(\eta)|\leq\frac{1}{4m^2} + \frac{\alpha k^{-1/\alpha}}{4m^{\frac{3\alpha-1}{\alpha}}}.
    \label{eq:example_bound_K}
\end{equation}
Thus, the bound required by H1 in the interval $\eta\in(0,\eta_{\mathrm{i}})$ can be constructed as
\begin{equation}
    \epsilon_{\mathrm{in}}(k)=\frac{1}{4m^2} + \frac{\alpha k^{-1/\alpha}}{4m^{\frac{3\alpha-1}{\alpha}}}+\frac{[(1-\alpha)\eta_{\mathrm{i}}]^{\frac{1+\alpha}{1-\alpha}}}{(1+\alpha)k}.
    \label{eq:example_etain}
\end{equation}
Moreover, both terms on the right-hand side of Eq.~\eqref{eq:example_DeltaK_bound} vanish as $\eta\to0^+$ for each fixed $k>0$. Thus, H1 is satisfied at the lower endpoint under the constraints in Eq.~\eqref{eq:example_alpha<1}. These conditions are consistent with what is usually referred to as the adiabatic regime: under the constraints of Eq.~\eqref{eq:example_alpha<1}, $\omega_k'/\omega_k^2\to0$ as $\eta\to0^+$, whereas when these constraints are not satisfied, the adiabatic parameter $\omega_k'/\omega_k^2$ either tends to a nonzero constant or diverges.

To verify H2, we use the large-$k$ behavior of the Bogoliubov coefficient $\beta_k$ \cite{Mamaev1976}. By dimensional analysis, its modulus depends on $k$ and $m$ only through the combination $km^{\alpha-1}$, and
\begin{equation}
    |\beta_k|^2=\mathcal{O}\left(\frac{m^4}{k^{\frac{4}{1-\alpha}}}\right)\;\Longrightarrow\;\left|\frac{\beta_k}{\alpha_k}\right|=\mathcal{O}\left(\frac{m^2}{k^{\frac{2}{1-\alpha}}}\right).
    \label{eq:example_beta_power}
\end{equation}
This rapid decay ensures that both integrals in Eq.~\eqref{eq:epsilon_integral} are UV-convergent. On the other hand, since we assumed $\alpha>1/3$ when verifying H1 at the initial endpoint, the fact that $|\beta_k/\alpha_k|\leq1$ implies that both integrals are also IR-convergent. Thus, H2 is satisfied under the same constraints as in Eq.~\eqref{eq:example_alpha<1}.

Finally, we examine H3. The limits required by Eq.~\eqref{eq:VdC_puntual_limit} and its counterpart for the initial boundary exist. Indeed,
\begin{equation}
    F_{\mathrm{in}}(k)=0,\qquad F_{\mathrm{out}}(k)=-\frac{ik^2}{4m^2}\frac{\beta_k^{*}}{\alpha_k},
    \label{eq:example_FinFout}
\end{equation}
and both the amplitudes and their limiting values are continuous in $k>0$ and $m^2>0$. Moreover, the bound in Eq.~\eqref{eq:example_bound_K} can be used to construct the integrable majorant
\begin{equation}
    F_0(k)=k^2\left|\frac{\beta_k}{\alpha_k}\right|\left(\frac{1}{4m^2} + \frac{\alpha k^{-1/\alpha}}{4m^{\frac{3\alpha-1}{\alpha}}}\right),
    \label{eq:example_F0}
\end{equation}
valid for both initial and final boundaries. Since the ultraviolet decay in Eq.~\eqref{eq:example_beta_power} is uniform over compact intervals of positive masses, the majorant can be chosen independently of $m$ on each such interval. Since $F_{\mathrm{in}}(k)=0$, H3$_k$ is automatically satisfied at the initial endpoint, so we only need to check the divergent-phase conditions at the final endpoint. The divergence required by Eq.~\eqref{eq:divergent_phase} holds as $\eta_{\mathrm{f}}\to\infty$ if and only if $\alpha\leq1/2$, so H3$_k$ is valid only in those cases. However, the divergence required by Eq.~\eqref{eq:divergent_phase_m} holds throughout the range $1/3<\alpha<1$, so H3$_{m^2}$ is satisfied at the final endpoint throughout this range.

In this case, the mass-integrated Feynman propagator allows us to compute differences $\mathrm{Im}\,\Gamma(m)-\mathrm{Im}\,\Gamma(m_{\mathrm{ref}})$ between two finite positive masses.

Let us move to the case $\alpha>1$, for which $\eta_{\mathrm{in}}=-\infty$ and $\eta_{\mathrm{out}}=0$. We demand $\xi\geq1/6$ to ensure $\omega_k^2>0$ for all times. The criteria in items~\ref{item1}--\ref{item3} are satisfied at the final endpoint for $k_0=0$, so H1 is verified there with a bound $\epsilon_{\mathrm{out}}$ independent of $k$. At the initial endpoint, instead, we need to construct the bound $\epsilon_{\mathrm{in}}(k)$ by hand. We note that the identities in Eqs.~\eqref{eq:example_negative_derivative} and \eqref{eq:example_K+DeltaK} also hold for $\eta<0$. Observing that the right-hand side of Eq.~\eqref{eq:example_negative_derivative} is nonpositive for any $\alpha>1$ and $\xi\geq1/6$, we obtain the same bound as in Eq.~\eqref{eq:example_mode_bound}. Since Eq.~\eqref{eq:example_bound_K} also holds in this case, integrating Eq.~\eqref{eq:example_K+DeltaK} between $\eta_{\mathrm{in}}=-\infty$ and $\eta<\eta_{\mathrm{i}}$ yields the same bound $\epsilon_{\mathrm{in}}(k)$ presented in Eq.~\eqref{eq:example_etain}. Moreover, both terms on the right-hand side of Eq.~\eqref{eq:example_DeltaK_bound}, with the lower integration limit replaced by $-\infty$, vanish as $\eta\to-\infty$ for each fixed $k>0$. Thus, H1 is satisfied at both endpoints.

To verify H2, we use the fact that the vacuum states are of infinite adiabatic order \cite{BeltranPalau2022}.  Thus, $|\beta_k/\alpha_k|$ decays faster than any inverse power of $k$, ensuring the UV convergence of both integrals in Eq.~\eqref{eq:epsilon_integral}. The IR convergence is straightforward to verify. Therefore, H2 is also satisfied.

Finally, the limits $F_{\mathrm{in}}(k)$ and $F_{\mathrm{out}}(k)$ are the same as those in Eq.~\eqref{eq:example_FinFout}, and the integrable majorant $F_0(k)$ in Eq.~\eqref{eq:example_F0} again applies to both boundaries. Since $F_{\mathrm{in}}(k)=0$, H3$_k$ is satisfied at the initial boundary. The divergence required by Eq.~\eqref{eq:divergent_phase} does not hold at the final boundary, but the criterion applied to the mass integral gives the required divergence in Eq.~\eqref{eq:divergent_phase_m}. Therefore, H3$_{m^2}$ is satisfied at that endpoint. Dimensional analysis yields $\mathrm{Im}\,\Gamma(m)\propto m^{3(1-\alpha)}$. Since $\alpha>1$, $\mathrm{Im}\,\Gamma(m_{\mathrm{ref}})\to0$ as $m_{\mathrm{ref}}\to\infty$, allowing us to take this limit in Eq.~\eqref{eq:vanished_m}.

The case $\alpha=1$ is special. Although hypotheses H1 and H2 are satisfied for $m>0$ and $\xi\geq1/6$, with H3$_k$ at the initial endpoint and H3$_{m^2}$ at the final endpoint, the imaginary part of the effective action is mass independent~\cite{BirrellDavies1982}. Thus, $\partial_{m^2}\mathrm{Im}\,\Gamma=0$, and $\mathrm{Im}\,\Gamma$ cannot be reconstructed by integrating the Feynman propagator over $m^2$.

\begin{table}[!ht]
    \caption{Power-law cosmologies with $m>0$. H1 and H2 are satisfied in all cases, while H3$_k$ applies at both endpoints in the first two cases. Mixed denotes H3$_k$ at the initial endpoint and H3$_{m^2}$ at the final endpoint.}
    \label{tab:power-law}
    \begin{ruledtabular}
        \begin{tabular}{cccc}
            $a(t)=t^\alpha$ & $\xi$ & Criterion & Result \\
            \hline
            $\alpha\in(1/3,1/2)$ & $1/6$ & H3$_k$ & Eq.~\eqref{eq:vanished} \\
            $\alpha=1/2$ & Any & H3$_k$ & Eq.~\eqref{eq:vanished} \\
            $\alpha\in(1/2,1)$ & $1/6$ & Mixed & Eq.~\eqref{eq:vanished_m} \\
            $\alpha=1$ & $\geq1/6$ & Mixed & $\partial_{m^2}\mathrm{Im}\,\Gamma=0$ \\
            $\alpha>1$ & $\geq1/6$ & Mixed & Eq.~\eqref{eq:vanished_m}, $m_{\mathrm{ref}}\to\infty$ \\
        \end{tabular}
    \end{ruledtabular}
\end{table}

Table~\ref{tab:power-law} summarizes our results for $m>0$. For $1/3<\alpha<1/2$ with conformal coupling, and for $\alpha=1/2$ with arbitrary coupling, the boundary contributions to $\mathrm{Im}\,\partial_{m^2}\Gamma$ vanish, and Eq.~\eqref{eq:vanished} holds. For $1/2<\alpha<1$ with conformal coupling, and for $\alpha>1$ with $\xi\geq1/6$, the boundary contributions vanish after integration over $m^2$, so that differences in the imaginary part of the effective action can be computed from Eq.~\eqref{eq:vanished_m}. For $\alpha>1$, one can further take the limit $m_{\mathrm{ref}}\to\infty$, since $\mathrm{Im}\,\Gamma(m_{\mathrm{ref}})\to0$. The case $\alpha=1$ is special, as the imaginary part of the effective action is mass independent. Outside the parameter ranges listed in Table~\ref{tab:power-law}, the present method does not establish the absence of boundary contributions.

\FloatBarrier
\subsection{Examples with nonzero boundary terms}
\label{subsec:examples_nonzero}

We consider three examples in $D=4$. In de Sitter spacetime, the unregularized momentum integral defining the final boundary term diverges for every $\eta_{\mathrm{f}}<0$. In the second example, the final boundary term has a finite, nonzero limit. Finally, in the power-law cosmology considered below, the final boundary term oscillates at fixed mass but vanishes in the late-time limit after integration between two finite positive masses.

\subsubsection{De Sitter spacetime}

We first consider the expanding Poincaré patch of de Sitter spacetime, studied in detail in Ref.~\cite{Akhmedov2025}. The scale factor in conformal time is
\begin{equation}
    a(\eta)=-\frac{1}{H\eta},\quad \eta\in(-\infty,0),
\end{equation}
where $H>0$ is the Hubble constant. We choose $\eta_{\mathrm{in}}=-\infty$ and $\eta_{\mathrm{out}}=0$. The mode equation~\eqref{eq:mode_eq} admits the exact normalized solutions
\begin{equation}
    \begin{aligned}
    u_k^{\mathrm{in}}(\eta) &= \frac{\sqrt{-\pi\eta}}{2} e^{-\frac{\pi\nu}{2} + \frac{i\pi}{4}} H^{(1)}_{i\nu}(-k\eta),\\
    u_k^{\mathrm{out}}(\eta) &= \sqrt{\frac{-\pi\eta}{2\sinh(\pi\nu)}} J_{i\nu}(-k\eta),
    \end{aligned}
\end{equation}
where $\nu^2=\frac{m^2}{H^2}+12\xi-\frac{9}{4}$, and $H^{(1)}$ and $J$ are the Hankel and Bessel functions of the first kind, respectively. We take $\nu>0$, so that the out modes have a well-defined positive frequency with respect to cosmic time in the asymptotic future~\cite{Akhmedov2025}.

The sufficient conditions for H1 given in items~\ref{item1}--\ref{item3} are satisfied for $k_0>0$ at the initial boundary $\eta_{\mathrm{in}}$, whereas the integrals in items \ref{item1} and \ref{item2} diverge for any $k_0\geq0$ at the final boundary $\eta_{\mathrm{out}}$. Indeed, the adiabatic parameter $\omega_k'/\omega_k^2$ tends to $(\nu^2+1/4)^{-1/2}$ as $\eta\to0^-$. Thus, there is no natural notion of an adiabatic vacuum in the asymptotic future in this example. Nevertheless, since the exact modes are known, we can construct explicitly the bound $\epsilon_{\mathrm{out}}(k)$ required by H1 in Eq.~\eqref{eq:epsilon_inout},
\begin{multline}
    \epsilon_{\mathrm{out}}(k) = \frac{e^{k^2\eta_{\mathrm f}^2/2}}{4H^2\nu^2} \left(1+\frac{k^2\eta_{\mathrm f}^2}{2} +\frac{k^4\eta_{\mathrm f}^4}{4}\right)\\
    +\frac{1}{4H^2(\nu^2+\tfrac14)} \left[1+\frac{k^2\eta_{\mathrm f}^2} {(\nu^2+\tfrac14)^{3/2}}\right].
\end{multline}
We emphasize that, although the bound in Eq.~\eqref{eq:epsilon_inout} exists, $\Delta K_{\mathrm{out}}$ does not vanish as $\eta\to0^-$ and thus fails to satisfy Eq.~\eqref{eq:DeltaK_limits}. Therefore, H1 is not satisfied at the final endpoint. The Bogoliubov coefficients in this example are independent of $k$,
\begin{equation}
    \alpha_k=\frac{e^{\pi\nu/2-i\pi/4}}{\sqrt{2\sinh(\pi\nu)}}, \qquad \beta_k= \frac{e^{-\pi\nu/2+i\pi/4}}{\sqrt{2\sinh(\pi\nu)}},
\end{equation}
so that the integral in Eq.~\eqref{eq:epsilon_integral} corresponding to the final boundary diverges with the above bound.

Moreover, using the exact modes, it is straightforward to verify that the boundary contribution $b_{\mathrm{f}}(\eta_{\mathrm{f}})$ in Eq.~\eqref{eq:traces_k_DeltaK} diverges for every $\eta_{\mathrm{f}}<0$ in the absence of an appropriate regularization. This shows that the divergence is intrinsic to the boundary contribution itself and does not arise from the coarse bound $\epsilon_{\mathrm{out}}(k)$ obtained above. Different regularization and subtraction prescriptions may yield different finite results for $b_{\mathrm{f}}(\eta_{\mathrm{f}})$. A more detailed analysis of this example is presented in Ref.~\cite{Akhmedov2025}, where the authors explicitly show the discrepancy between the mass integral of the Feynman propagator and the imaginary part of the effective action.

\subsubsection{A solvable model with a finite boundary contribution}

Nonvanishing boundary contributions are not exclusive to de Sitter spacetime. Consider, for instance, a toy model in $D=4$ with a scale factor
\begin{equation}
    a(\eta)=\mathrm{sech}(\rho\eta),
\end{equation}
with $\rho>0$. We choose the time interval with endpoints $\eta_{\mathrm{in}}=-\infty$ and $\eta_{\mathrm{out}}=0$. For conformal coupling $\xi=1/6$, the mode equation is
\begin{equation}
    u_k''(\eta)+\left[k^2+m^2\mathrm{sech}^2(\rho\eta)\right]u_k(\eta)=0,
    \label{eq:example:mode_sech}
\end{equation}
which can be solved analytically for $m^2=2\rho^2$. In this case, we choose
\begin{equation}
\begin{aligned}
    u_k^{\mathrm{in}}(\eta)
    &=\frac{k-i\rho\tanh(\rho\eta)}{k+i\rho}
    \frac{e^{-ik\eta}}{\sqrt{2k}} \underset{\eta\to-\infty}{\sim}
    \frac{e^{-ik\eta}}{\sqrt{2k}},\\
    u_k^{\mathrm{out}}(\eta)
    &=\frac{1}{\sqrt{2\omega_k(0)}}
    \biggl[\cos(k\eta)-\frac{\rho}{k}\tanh(\rho\eta)\sin(k\eta)\\
    &\quad-\frac{i\omega_k(0)}{k^2+\rho^2}
    \bigl(k\sin(k\eta)+\rho\tanh(\rho\eta)\cos(k\eta)\bigr)\biggr]
    \\
    &\underset{\eta\to0^-}{\sim}
    \frac{e^{-i\omega_k(0)\eta}}{\sqrt{2\omega_k(0)}}
\end{aligned}
\end{equation}
as the positive-frequency modes at the initial and final boundaries, respectively. The \textit{in} and \textit{out} vacua are of infinite and zeroth adiabatic order, respectively. Nevertheless, the Bogoliubov coefficients decay sufficiently rapidly for large $k$,
\begin{equation}
    \left|\frac{\beta_k}{\alpha_k}\right| = \left(\frac{\sqrt{k^2+2\rho^2}-k}{\sqrt{k^2+2\rho^2}+k}\right)^2=\mathcal{O}(k^{-4}).
\end{equation}
It is straightforward to verify that H1 and H2 hold. However, neither H3$_k$ nor H3$_{m^2}$ holds at the final boundary $\eta_{\mathrm{out}}=0$.

The derivatives with respect to $m^2$ in Eq.~\eqref{eq:traces_int_k} cannot be evaluated directly from the modes given above, since we set $m^2=2\rho^2$ before solving the mode equation. We can circumvent this difficulty by differentiating Eq.~\eqref{eq:example:mode_sech} with respect to $m^2$ at fixed $\rho$ before imposing this relation. Combining the resulting equation with the original one, we obtain
\begin{equation}
    \frac{\dd}{\dd\eta}\left[
    u_k^2\partial_{m^2}\left(\frac{u_k'}{u_k}\right)
    \right]=-a^2u_k^2,
\end{equation}
which holds for arbitrary $m^2$. Integrating this identity and using the boundary data in Eq.~\eqref{eq:initial_data}, we obtain, for $m^2=2\rho^2$, the following expressions for the functions appearing in Eq.~\eqref{eq:traces_k_DeltaK}
\begin{multline}
    K+\Delta K_{\mathrm{out}}
    =-\frac{i}{4(k^2+2\rho^2)}\\
    -\int_0^\eta\dd\eta_1\,
    \mathrm{sech}^2(\rho\eta_1)
    \left[u_k^{\mathrm{out}}(\eta_1)\right]^2,
\end{multline}
and
\begin{equation}
    K^*+\Delta K_{\mathrm{in}}
    =-\int_{-\infty}^\eta\dd\eta_1\,
    \mathrm{sech}^2(\rho\eta_1)
    \left[u_k^{\mathrm{in}*}(\eta_1)\right]^2.
\end{equation}
Therefore, taking the respective temporal limits, we obtain
\begin{equation}
    \lim_{\eta_{\mathrm{i}}\to-\infty} b_{\mathrm{i}}(\eta_{\mathrm{i}})=0,
\end{equation}
and
\begin{equation}
    \lim_{\eta_{\mathrm{f}}\to0^-} b_{\mathrm{f}}(\eta_{\mathrm{f}}) = -\frac{V\sqrt{2}\rho}{160\pi^2}\left(16-5\pi\right).
\end{equation}

\subsubsection{Oscillatory boundary contributions in power-law cosmologies}

To conclude this section, we return to the power-law cosmology $a(t)=t^{\alpha}$ considered in Sec.~\ref{subsec:power-law}, with $\alpha>1/2$, $D=4$, and $\xi=1/6$. This example illustrates that boundary contributions may persist at fixed mass, even when the conformal time interval extends to infinity in the future, as occurs for $1/2<\alpha\leq1$. These contributions vanish, however, after integration over $m^2$. We have already verified that H1 and H2 hold, with H3$_k$ at the initial boundary and H3$_{m^2}$ at the final boundary, whereas the divergence required by Eq.~\eqref{eq:divergent_phase} does not occur at the latter.

The validity of H1 and H2 implies that the contribution from $\Delta K_{\mathrm{out}}$ to $b_{\mathrm{f}}(\eta_{\mathrm{f}})$ in Eq.~\eqref{eq:traces_k_DeltaK} vanishes as $\eta_{\mathrm{f}}\to\eta_{\mathrm{out}}$. Let us now examine the remaining contribution,
\begin{equation}
    \frac{V\,(4\pi)^{-d/2}}{\Gamma(d/2)}\mathrm{Im}\int_0^\infty\dd k\,k^{d-1}\frac{\beta_k^*}{\alpha_k}K.
\end{equation}
In this case, the function $K$ defined in Eq.~\eqref{eq:K} reads
\begin{equation}
    K = -\left[\frac{i\,t_{\mathrm{f}}^{2\alpha}}{4\omega_k^2} + \frac{\alpha k^2\,t_{\mathrm{f}}^{3\alpha-1}}{4\omega_k^5}\right] e^{-2i\int^{t_{\mathrm{f}}} \dd t\sqrt{m^2+k^2t^{-2\alpha}}},
    \label{eq:counterexamples_Kout}
\end{equation}
where $t_{\mathrm{f}}=[(1-\alpha)\eta_{\mathrm{f}}]^{1/(1-\alpha)}$ for $\alpha\neq1$ and $t_{\mathrm{f}}=e^{\eta_{\mathrm{f}}}$ for $\alpha=1$. We have used the change of variable $\dd\eta=t^{-\alpha}\dd t$ in the phase integral. In all cases, the limit $\eta_{\mathrm{f}}\to\eta_{\mathrm{out}}$ corresponds to $t_{\mathrm{f}}\to\infty$. Since $1-2\alpha<0$, the integration constant can be chosen so that, for each fixed $k>0$, the oscillatory phase admits the late-time expansion
\begin{equation}
    \int^{t_{\mathrm{f}}} \dd t\sqrt{m^2+k^2t^{-2\alpha}} = m\,t_{\mathrm{f}} + \mathcal{O}(t_{\mathrm{f}}^{1-2\alpha}),
\end{equation}
so that Eq.~\eqref{eq:counterexamples_Kout} becomes
\begin{equation}
    K = -\frac{i}{4m^2}e^{-2i\,mt_{\mathrm{f}}}+\mathcal{O}(t_{\mathrm{f}}^{1-2\alpha}),
\end{equation}
and, by the dominated convergence theorem,
\begin{equation}
    b_{\mathrm f}(t_{\mathrm f})\simeq -\frac{V}{16\pi^2m^2}\mathrm{Re}\left[e^{-2i\,mt_{\mathrm{f}}}\int_0^\infty \dd k\,k^2\frac{\beta_k^*}{\alpha_k}\right],
    \label{eq:last_oscillatory}
\end{equation}
where we have neglected terms that vanish as $t_{\mathrm f}\to\infty$. The final boundary contribution has no limit as $t_{\mathrm f}\to\infty$ provided that the momentum integral is nonzero. In this case, the boundary contribution cannot be neglected.

We can now see explicitly why the boundary contribution vanishes after integration over $m^2$. Indeed, the dimensional analysis of Sec.~\ref{subsec:power-law} determines the mass dependence of the momentum integral,
\begin{equation}
    \int_0^\infty \dd k\,k^2\frac{\beta_k^*}{\alpha_k} = \left(\frac{m}{m_{\mathrm{ref}}}\right)^{3(1-\alpha)} \int_0^\infty \dd k\,k^2 \frac{\beta_{k,\mathrm{ref}}^{*}}{\alpha_{k,\mathrm{ref}}},
\end{equation}
where $\alpha_{k,\mathrm{ref}}$ and $\beta_{k,\mathrm{ref}}$ are the Bogoliubov coefficients evaluated at the reference mass $m_{\mathrm{ref}}$. Retaining only the leading oscillatory term in Eq.~\eqref{eq:last_oscillatory} and integrating over $m^2$, we obtain
\begin{multline}
    \int_{m_{\mathrm{ref}}^2}^{m^2}\dd \widetilde{m}^2\,b_{\mathrm f}(t_{\mathrm f};\widetilde{m}) \simeq -\frac{V}{16\pi^2m_{\mathrm{ref}}\,t_{\mathrm f}} \\
    \times\mathrm{Im}\left[ \left( e^{-2im_{\mathrm{ref}}t_{\mathrm f}} - \left(\frac{m}{m_{\mathrm{ref}}}\right)^{2-3\alpha}e^{-2imt_{\mathrm f}} \right)\right.\\
    \left. \times \int_0^\infty\dd k\,k^2 \frac{\beta_{k,\mathrm{ref}}^{*}}{\alpha_{k,\mathrm{ref}}} \right],
\end{multline}
which vanishes as $t_{\mathrm f}\to\infty$. This calculation illustrates the mechanism behind the cancellation of the boundary contribution after mass integration, already established in Sec.~\ref{subsec:power-law}.

\bigskip

In summary, in this section we first studied two examples of cosmological interest and then examined three scenarios in which some of the hypotheses introduced in Sec.~\ref{sec:adiabatic} fail and the boundary contributions cannot be neglected. In Sec.~\ref{subsec:static-examples}, we considered a scale factor $a(\eta)$ approaching nonzero constants as $\eta\to\pm\infty$ and established sufficient conditions on its regularity and the asymptotic decay of its derivatives that ensure vanishing boundary contributions to $\mathrm{Im}\,\partial_{m^2}\Gamma$. This result complements the observation in Ref.~\cite{Akhmedov2025} that the boundary contributions are expected to vanish in such cases.

In Sec.~\ref{subsec:power-law}, we studied power-law cosmologies in $D=4$ with a scale factor $a(t)=t^\alpha$ in cosmic time, with $\alpha\neq0$ and $t>0$. We found that the requirement of an asymptotic adiabatic regime near the initial singularity $t\to0^+$ restricts the range of parameters for which our method applies. Nevertheless, we identified cases in which the boundary contributions vanish, either at fixed mass or after mass integration. Power-law cosmologies thus provide an example in which the mass-integrated Feynman propagator method applies even though the scale factor is unbounded. The results are summarized in Table~\ref{tab:power-law}.

Finally, in Sec.~\ref{subsec:examples_nonzero}, we examined three examples in which the boundary contributions are relevant. In de Sitter spacetime, the final boundary contribution diverges in the absence of an appropriate regularization. In the toy model $a(\eta)=\mathrm{sech}(\rho\eta)$, it has a finite, nonzero limit, when the out vacuum state is chosen at  $\eta=0$.  We also complemented our analysis of power-law cosmologies by showing that, for certain parameter values, the final boundary contribution oscillates indefinitely at fixed mass but vanishes after mass integration.

\section{Conclusions}

In this work, we have investigated the conditions under which the imaginary part of the in-out effective action can be reconstructed from the mass-integrated coincident Feynman propagator. The central point is that, as already mentioned in Refs.~\cite{Akhmedov2025,ZhouZhang2026}, differentiating the effective action with respect to the squared mass involves not only the integrated propagator but also a boundary contribution associated with the mass dependence of the initial and final quantum states. Neglecting this contribution can lead to an incorrect determination of the vacuum persistence probability.

We first derived the boundary contribution for general Gaussian boundary states and expressed it, in spatially flat FLRW spacetimes, in terms of the corresponding mode functions and Bogoliubov coefficients. This representation allowed us to formulate sufficient conditions for its vanishing. The analysis separates three distinct requirements: control of the evolution of the modes in the asymptotic regions, ultraviolet convergence of the momentum integrals, and suppression of the remaining oscillatory contributions. The latter can be achieved either through increasingly rapid oscillations in momentum space or after integration over the squared mass. These results show that the Hadamard ultraviolet structure of the boundary states, although essential for renormalization and convergence, is not by itself sufficient to guarantee the vanishing of the boundary terms.

We applied these criteria to several cosmological backgrounds. For asymptotically static geometries, we obtained sufficient regularity and decay conditions on the scale factor that ensure the absence of boundary contributions. For power-law FLRW cosmologies, we found that the validity of the reconstruction depends sensitively on the expansion parameter and the curvature coupling. In particular, the boundary contributions can vanish at fixed mass in certain parameter ranges, whereas in other cases they vanish only after integration between two finite positive masses. This distinction is important: the mass-integrated propagator prescription can remain valid even when the corresponding boundary contribution does not vanish at fixed mass.

We also examined examples in which the boundary terms cannot be neglected. In the  Poincaré patch of de Sitter spacetime, the unregularized final boundary contribution is divergent. In a solvable background with a scale factor proportional to $\mathrm{sech}(\rho\eta)$, it approaches a finite but nonzero value. Finally, for power-law cosmologies with sufficiently rapid late-time expansion, we showed explicitly that the boundary contribution can oscillate indefinitely at fixed mass while vanishing after integration over a finite mass interval. This provides a concrete illustration of the mechanism underlying the mass-integrated reconstruction.

Taken together, these results establish that the agreement between the propagator and Bogoliubov prescriptions for vacuum persistence depends on the asymptotic properties of both the geometry and the boundary states. They also clarify why the existence of a well-defined Bogoliubov transformation and the Hadamard character of the states do not, on their own, guarantee that the boundary contributions can be discarded at fixed mass. The criteria developed here provide a framework for assessing the validity of the propagator-based reconstruction in a broad class of cosmological backgrounds.

\begin{acknowledgments}
The authors thank CONICET and UNCuyo for financial support.
\end{acknowledgments}

\section*{Data Availability}
No data were created or analyzed in this study.

\appendix

\section{A generalization of van der Corput's lemma}
\label{appendix}

\begin{lemma}[van der Corput {\cite[Chap.~VIII, Prop. 2(ii)]{Stein1993}}]
Let $a,b\in\mathbb{R}$, with $a<b$, and let
$\varphi\in C^2([a,b];\mathbb{R})$. If $\varphi'$ is monotone and
\begin{equation}
    m:=\min_{x\in[a,b]}|\varphi'(x)|>0,
\end{equation}
then
\begin{equation}
    \left|\int_a^b\dd x\,e^{i\varphi(x)}\right|
    \leq\frac{3}{m}.
    \label{app:VdC}
\end{equation}
\end{lemma}

\begin{theorem}
\label{app:theorem_VdC}
Let $-\infty\leq a_0<b_0\leq\infty$, and let $\lambda$ be a real parameter approaching a finite or infinite value $\lambda_0$. Consider
\begin{equation}
    \begin{aligned}
        F(\cdot,\lambda)&\in C((a_0,b_0);\mathbb{C}),\\
        \varphi(\cdot,\lambda)&\in C^2((a_0,b_0);\mathbb{R}).
    \end{aligned}
\end{equation}
Assume that the following conditions hold.
\begin{enumerate}
    \item The finite pointwise limit
    \begin{equation}
        F_{\lambda_0}(x):=
        \lim_{\lambda\to\lambda_0}F(x,\lambda)
        \label{app:pointwise_limit}
    \end{equation}
    exists for every $x\in(a_0,b_0)$ and defines a continuous function on this interval.

    \item There exists a $\lambda$-independent majorant $F_0(x)$ such that
    \begin{equation}
        |F(x,\lambda)|\leq F_0(x),\qquad
        \int_{a_0}^{b_0}\dd x\,F_0(x)<\infty,
        \label{app:majorant}
    \end{equation}
    for $\lambda$ sufficiently close to $\lambda_0$.

    \item For every $a,b\in\mathbb{R}$ satisfying $a_0<a<b<b_0$, the function $\partial_x\varphi(\cdot,\lambda)$ is monotone on $[a,b]$ for $\lambda$ sufficiently close to $\lambda_0$, and
    \begin{equation}
        \lim_{\lambda\to\lambda_0}
        \min_{x\in[a,b]}|\partial_x\varphi(x,\lambda)|
        =\infty.
        \label{app:divergent_phase}
    \end{equation}
\end{enumerate}
Then,
\begin{equation}
    \lim_{\lambda\to\lambda_0}
    \int_{a_0}^{b_0}\dd x\,
    F(x,\lambda)e^{i\varphi(x,\lambda)}=0.
    \label{app:vanishing_integral}
\end{equation}
\end{theorem}

\begin{proof}
Since $F(x,\lambda)\to F_{\lambda_0}(x)$ pointwise and
\begin{equation}
    |F(x,\lambda)-F_{\lambda_0}(x)|
    \leq 2F_0(x),
\end{equation}
with $F_0$ integrable, we have
\begin{equation}
    \lim_{\lambda\to\lambda_0}
    \int_{a_0}^{b_0}\dd x\,
    |F(x,\lambda)-F_{\lambda_0}(x)|=0.
    \label{app:amplitude_convergence}
\end{equation}
Moreover,
\begin{equation}
    \begin{aligned}
        &\left|\int_{a_0}^{b_0}\dd x\,
        F(x,\lambda)e^{i\varphi(x,\lambda)}\right|\\
        &\leq\int_{a_0}^{b_0}\dd x\,
        |F(x,\lambda)-F_{\lambda_0}(x)|\\
        &\quad+\left|\int_{a_0}^{b_0}\dd x\,
        F_{\lambda_0}(x)e^{i\varphi(x,\lambda)}\right|.
    \end{aligned}
\end{equation}
Therefore, by Eq.~\eqref{app:amplitude_convergence}, it suffices to prove that
\begin{equation}
    \lim_{\lambda\to\lambda_0}
    \int_{a_0}^{b_0}\dd x\,
    F_{\lambda_0}(x)e^{i\varphi(x,\lambda)}=0.
    \label{app:limiting_amplitude}
\end{equation}

Let $\varepsilon>0$. Since $|F_{\lambda_0}(x)|\leq F_0(x)$, we can choose $a,b\in\mathbb{R}$, with $a_0<a<b<b_0$, such that
\begin{equation}
    \int_{a_0}^{a}\dd x\,|F_{\lambda_0}(x)|
    +\int_b^{b_0}\dd x\,|F_{\lambda_0}(x)|
    <\frac{\varepsilon}{2}.
    \label{app:tails}
\end{equation}
Since $F_{\lambda_0}$ is continuous on the compact interval $[a,b]$, there exists a finite partition
\begin{equation}
    a=x_0<x_1<\cdots<x_N=b
\end{equation}
such that
\begin{equation}
    \sum_{j=1}^{N}
    \int_{x_{j-1}}^{x_j}\dd x\,
    |F_{\lambda_0}(x)-F_{\lambda_0}(x_{j-1})|
    <\frac{\varepsilon}{2}.
    \label{app:partition}
\end{equation}
Adding and subtracting $F_{\lambda_0}(x_{j-1})$ in each subinterval and using Eqs.~\eqref{app:tails} and \eqref{app:partition}, we obtain
\begin{equation}
    \begin{aligned}
        &\left|\int_{a_0}^{b_0}\dd x\,
        F_{\lambda_0}(x)e^{i\varphi(x,\lambda)}\right|\\
        &\leq\varepsilon+
        \sum_{j=1}^{N}|F_{\lambda_0}(x_{j-1})|
        \left|\int_{x_{j-1}}^{x_j}\dd x\,
        e^{i\varphi(x,\lambda)}\right|.
    \end{aligned}
    \label{app:partition_bound}
\end{equation}
Applying Eq.~\eqref{app:VdC} to each subinterval yields, for $\lambda$ sufficiently close to $\lambda_0$,
\begin{equation}
    \begin{aligned}
        &\left|\int_{a_0}^{b_0}\dd x\,
        F_{\lambda_0}(x)e^{i\varphi(x,\lambda)}\right|\\
        &\leq\varepsilon+
        \frac{3\displaystyle\sum_{j=1}^{N}
        |F_{\lambda_0}(x_{j-1})|}
        {\displaystyle\min_{x\in[a,b]}
        |\partial_x\varphi(x,\lambda)|}.
    \end{aligned}
\end{equation}
Since the partition is independent of $\lambda$, Eq.~\eqref{app:divergent_phase} implies
\begin{equation}
    \limsup_{\lambda\to\lambda_0}
    \left|\int_{a_0}^{b_0}\dd x\,
    F_{\lambda_0}(x)e^{i\varphi(x,\lambda)}\right|
    \leq\varepsilon.
\end{equation}
As $\varepsilon$ is arbitrary, the result follows.
\end{proof}

\begin{corollary}
\label{app:corollary_VdC}
If $F_{\lambda_0}(x)=0$ for every $x\in(a_0,b_0)$, condition 3 of Theorem~\ref{app:theorem_VdC} can be dropped.
\end{corollary}

\begin{proof}
The result follows immediately from Eq.~\eqref{app:amplitude_convergence} and the inequality
\begin{equation}
    \left|\int_{a_0}^{b_0}\dd x\,
    F(x,\lambda)e^{i\varphi(x,\lambda)}\right|
    \leq\int_{a_0}^{b_0}\dd x\,|F(x,\lambda)|.
\end{equation}
\end{proof}

\section{Error bounds for the \mbox{WKB} approximation and its mass derivatives}
\label{app:Olver}

\begin{theorem}[Olver {\cite[Chap.~6, Theorem~2.2]{Olver}}]
\label{app:Olver_theorem}
Let $\omega_k^2$ be a strictly positive, twice continuously differentiable function on an interval $(a,b)$, and let $g$ be a continuous real- or complex-valued function on this interval. Consider the differential equation
\begin{equation}
    u_k''(\eta)=\left[-\omega_k^2(\eta)+g(\eta)\right]u_k(\eta).
    \label{app:mode_eq}
\end{equation}
Let $\eta_0$ be an arbitrary finite or infinite point in the closure of $(a,b)$, and define
\begin{equation}
    \begin{aligned}
        r_k&=\frac34\frac{(\omega_k')^2}{\omega_k^3}
        -\frac12\frac{\omega_k''}{\omega_k^2}
        -\frac{g}{\omega_k},\\
        \delta_k(\eta,\eta_0)&:=\left|\int_{\eta_0}^{\eta}
        \dd\eta_1\,|r_k(\eta_1)|\right|.
    \end{aligned}
    \label{app:r_delta}
\end{equation}
Provided that $\delta_k(\eta,\eta_0)<\infty$, Eq.~\eqref{app:mode_eq} admits a solution of the form
\begin{equation}
    \begin{aligned}
        u_k(\eta)&=U_k(\eta)[1+\epsilon(\eta)],\\
        U_k(\eta)&:=\frac{e^{-i\int^\eta\dd\eta_1\,\omega_k(\eta_1)}}
        {\sqrt{2\omega_k(\eta)}},
    \end{aligned}
\end{equation}
where $\epsilon$ satisfies the integral equation
\begin{equation}
    \begin{aligned}
        \epsilon(\eta)
        ={}&\frac{1}{2i}\int_\eta^{\eta_0}\dd\eta_1\,
        [e^{-2i\psi_k(\eta,\eta_1)}-1]\\
        &\quad\times r_k(\eta_1)[1+\epsilon(\eta_1)],
    \end{aligned}
    \label{app:epsilon_integral}
\end{equation}
with
\begin{equation}
    \psi_k(\eta,\eta_1):=\int_\eta^{\eta_1}
    \dd\eta_2\,\omega_k(\eta_2),
    \label{app:phase}
\end{equation}
and the bounds
\begin{equation}
    |\epsilon(\eta)|,\quad
    \frac{|\epsilon'(\eta)|}{\omega_k(\eta)}
    \leq e^{\delta_k(\eta,\eta_0)}-1.
    \label{app:Olver_bounds}
\end{equation}
\end{theorem}

The integral representation of the positive-frequency solution is adapted from Eq.~(2.23) of Ref.~\cite{Olver}.

\begin{lemma}[Gr\"onwall's inequality {\cite[cf.][Lemma~1]{Bellman1943}}]
\label{app:Gronwall}
Let $f$, $g$, and $h$ be nonnegative continuous functions on
$[a,b)$, with $b$ finite or infinite, $h$ nonincreasing, and
$g$ integrable. If $f$ is bounded and satisfies
\begin{equation}
    f(x)\leq h(x)+\int_x^b\dd y\,g(y)f(y),
\end{equation}
then
\begin{equation}
    f(x)\leq h(x)\exp\left[\int_x^b\dd y\,g(y)\right].
\end{equation}
\end{lemma}

We now specialize to $g=0$ in Eq.~\eqref{app:mode_eq}
on the interval $(\eta_{\mathrm f},\eta_{\mathrm{out}})$.
The dependence on $m^2$ enters through the frequency
\begin{equation}
    \begin{aligned}
        \omega_k^2&=k^2+a^2\left[m^2+(\xi-\xi_D)R\right],\\
        \partial_{m^2}\omega_k&=\frac{a^2}{2\omega_k}.
    \end{aligned}
    \label{app:frequency}
\end{equation}
Hereafter, we assume that $\omega_k^2$ is of class $C^3$
in $\eta$, with sufficient regularity of the background
to differentiate with respect to $m^2$ on compact
subintervals.

We first consider a finite reference point
$\eta_0\in(\eta_{\mathrm f},\eta_{\mathrm{out}})$.
The case $\eta_0=\eta_{\mathrm{out}}$, including a possibly
infinite or singular endpoint, will be obtained by taking
the limit $\eta_0\to\eta_{\mathrm{out}}$.
For $\eta\leq\eta_0$, Eq.~\eqref{app:r_delta} gives
\begin{equation}
    \delta_k(\eta,\eta_0)\leq\delta_k(\eta,\eta_{\mathrm{out}}).
    \label{app:delta_out}
\end{equation}
Thus, we may replace $\delta_k(\eta,\eta_0)$ by
$\delta_k(\eta,\eta_{\mathrm{out}})$ in Eq.~\eqref{app:Olver_bounds}.

\begin{lemma}
\label{app:improved_bound}
Let $\epsilon$, $r_k$, and $\delta_k(\eta,\eta_0)$ be as in
Theorem~\ref{app:Olver_theorem}. Suppose that
\begin{equation}
    \log C:=
    \int_{\eta_{\mathrm f}}^{\eta_{\mathrm{out}}}
    \dd\eta_1\,\sup_{k\geq k_0}|r_k(\eta_1)|<\infty.
    \label{app:integrable_r}
\end{equation}
Here $C\geq1$ is independent of $\eta$, $\eta_0$, and $k$.
Then, for every $\eta\in(\eta_{\mathrm f},\eta_0]$
and $k\geq k_0$,
\begin{equation}
    \begin{aligned}
        &\frac{|\epsilon'(\eta)|}{\omega_k(\eta)}
        \leq\frac{|r_k(\eta)|}{\omega_k(\eta)}\\
        &\quad+C\int_\eta^{\eta_{\mathrm{out}}}\dd\eta_1
        \left[
        \left|\left(\frac{r_k}{\omega_k}\right)'\right|
        +\delta_k(\eta_1,\eta_{\mathrm{out}})|r_k|
        \right],
    \end{aligned}
    \label{app:improved_epsilon}
\end{equation}
provided that the integral on the right-hand side converges.
\end{lemma}

\begin{proof}
Differentiating Eq.~\eqref{app:epsilon_integral} with
respect to $\eta$, we obtain
\begin{equation}
    \begin{aligned}
        \frac{\epsilon'(\eta)}{\omega_k(\eta)}
        ={}&\int_\eta^{\eta_0}
        \dd\eta_1\,e^{-2i\psi_k(\eta,\eta_1)}\\
        &\quad\times r_k(\eta_1)[1+\epsilon(\eta_1)].
    \end{aligned}
    \label{app:epsilon_prime}
\end{equation}
Below, we omit the arguments for brevity.

Since $\partial_{\eta_1}\psi_k(\eta,\eta_1)=\omega_k(\eta_1)$,
integration by parts gives
\begin{equation}
    \begin{aligned}
        \int_\eta^{\eta_0}\dd\eta_1\,e^{-2i\psi_k}r_k
        ={}&-\frac{1}{2i}
        \left[e^{-2i\psi_k}\frac{r_k}{\omega_k}\right]
        _\eta^{\eta_0}\\
        &+\frac{1}{2i}
        \int_\eta^{\eta_0}\dd\eta_1\,
        e^{-2i\psi_k}\left(\frac{r_k}{\omega_k}\right)'.
    \end{aligned}
\end{equation}
The upper boundary term can be estimated using
\begin{equation}
    \frac{|r_k(\eta_0)|}{\omega_k(\eta_0)}
    \leq\frac{|r_k(\eta)|}{\omega_k(\eta)}
    +\int_\eta^{\eta_0}\dd\eta_1
    \left|\left(\frac{r_k}{\omega_k}\right)'\right|.
\end{equation}
Using $|e^{-2i\psi_k}|=1$ and the inequality above, we obtain
\begin{equation}
    \begin{aligned}
        \left|\int_\eta^{\eta_0}
        \dd\eta_1\,e^{-2i\psi_k}r_k\right|
        \leq{}&\frac{|r_k(\eta)|}{\omega_k(\eta)}\\
        &+\int_\eta^{\eta_{\mathrm{out}}}\dd\eta_1
        \left|\left(\frac{r_k}{\omega_k}\right)'\right|.
    \end{aligned}
    \label{app:first_term}
\end{equation}
Moreover, Eqs.~\eqref{app:Olver_bounds}, \eqref{app:delta_out},
and~\eqref{app:integrable_r} imply
\begin{equation}
    |\epsilon(\eta)|\leq\delta_k(\eta,\eta_0)e^{\delta_k(\eta,\eta_0)}
    \leq C\delta_k(\eta,\eta_{\mathrm{out}}),
\end{equation}
so that
\begin{equation}
    \begin{aligned}
        &\left|\int_\eta^{\eta_0}
        \dd\eta_1\,e^{-2i\psi_k}r_k\epsilon\right|\\
        &\qquad\leq C\int_\eta^{\eta_{\mathrm{out}}}
        \dd\eta_1\,\delta_k(\eta_1,\eta_{\mathrm{out}})|r_k|.
    \end{aligned}
\end{equation}
Combining these estimates proves
Eq.~\eqref{app:improved_epsilon}.
\end{proof}

\begin{proposition}
\label{app:mass_derivatives}
Suppose that the following conditions hold for some
$k_0\geq0$ and for all $m^2$ in a neighborhood of the
value under consideration, with common integrable
majorants in conditions~1 and~2.
\begin{enumerate}
    \item The functions
    \begin{equation}
        \sup_{k\geq k_0}|r_k(\eta)|,\qquad
        \sup_{k\geq k_0}|\partial_{m^2}r_k(\eta)|
    \end{equation}
    are integrable over
    $(\eta_{\mathrm f},\eta_{\mathrm{out}})$.

    \item The integral
    \begin{multline}
        \int_{\eta_{\mathrm f}}^{\eta_{\mathrm{out}}}
        \dd\eta_1\,\sup_{k\geq k_0}
        \Bigg[|\partial_{m^2}\omega_k(\eta_1)|\\
        \times\int_{\eta_1}^{\eta_{\mathrm{out}}}
        \dd\eta_2
        \left(
        \left|\left(\frac{r_k}{\omega_k}\right)'\right|
        +\delta_k(\eta_2,\eta_{\mathrm{out}})|r_k|
        \right)\Bigg]
        \label{app:condition2}
    \end{multline}
    converges.

    \item There exists a constant $M^2>0$, independent of
    $\eta$ and $m^2$, such that
    \begin{equation}
        m^2+(\xi-\xi_D)R(\eta)\geq M^2
    \end{equation}
    throughout $(\eta_{\mathrm f},\eta_{\mathrm{out}})$.
\end{enumerate}
Let $\epsilon$ be the error in
Theorem~\ref{app:Olver_theorem} with
$\eta_0=\eta_{\mathrm{out}}$, and assume that $\epsilon$
and $\epsilon'$ are differentiable with respect to $m^2$.
Then the quantities
\begin{equation}
    |\partial_{m^2}\epsilon|,
    \qquad
    \frac{|\partial_{m^2}\epsilon'|}{\omega_k}
    \label{app:mass_limits}
\end{equation}
are uniformly bounded for $\eta\in(\eta_{\mathrm f},\eta_{\mathrm{out}})$
and $k\geq k_0$, and tend to zero uniformly in $k\geq k_0$
as $\eta\to\eta_{\mathrm{out}}$.
\end{proposition}

\begin{proof}
We first derive bounds independent of the finite reference
point $\eta_0$. By condition~1, the constant $C$ in
Lemma~\ref{app:improved_bound} can be chosen uniformly
in $m^2$ by taking
\begin{equation}
    \log C:=\int_{\eta_{\mathrm f}}^{\eta_{\mathrm{out}}}
    \dd\eta\,\sup_{m^2}\sup_{k\geq k_0}|r_k(\eta)|,
\end{equation}
where the supremum over $m^2$ is taken over the neighborhood
under consideration.
From condition~3 and Eq.~\eqref{app:frequency},
\begin{equation}
    \frac{\partial_{m^2}\omega_k}{\omega_k}
    =\frac{a^2}{2\omega_k^2}
    \leq\frac{1}{2M^2}.
    \label{app:mass_ratio}
\end{equation}
Since $\partial_{m^2}\omega_k>0$ and the inner integral in
Eq.~\eqref{app:condition2} is nonincreasing in its lower limit,
condition~2 ensures its convergence for every
$\eta\in(\eta_{\mathrm f},\eta_{\mathrm{out}})$.
Multiplying the bound~\eqref{app:improved_epsilon} of
Lemma~\ref{app:improved_bound} by
$|\partial_{m^2}\omega_k|$ and using Eq.~\eqref{app:mass_ratio}
in the first term gives
\begin{equation}
    \begin{aligned}
        &|\partial_{m^2}\omega_k|
        \frac{|\epsilon'|}{\omega_k}
        \leq\frac{|r_k|}{2M^2}\\
        &\quad+C|\partial_{m^2}\omega_k|\\
        &\qquad\times
        \int_\eta^{\eta_{\mathrm{out}}}\dd\eta_1
        \left[
        \left|\left(\frac{r_k}{\omega_k}\right)'\right|
        +\delta_k(\eta_1,\eta_{\mathrm{out}})|r_k|
        \right].
    \end{aligned}
    \label{app:phase_bound}
\end{equation}
By conditions~1 and~2, the right-hand side admits an
integrable majorant independent of $k$, $\eta_0$, and
$m^2$ in the neighborhood under consideration. Hence,
\begin{equation}
    \int_{\eta_{\mathrm f}}^{\eta_0}
    \dd\eta\,\sup_{k\geq k_0}
    \left[
    |\partial_{m^2}\omega_k|
    \frac{|\epsilon'|}{\omega_k}
    \right]<\infty,
    \label{app:phase_integrability}
\end{equation}
with a bound independent of $\eta_0$ and $m^2$.

Fix $\eta$ and $k$. Using Eq.~\eqref{app:epsilon_prime} and the identity
\begin{equation}
    \psi_k(\eta,\eta_2)+\psi_k(\eta_2,\eta_1)=\psi_k(\eta,\eta_1),
\end{equation}
we obtain
\begin{equation}
    \begin{aligned}
        &\frac{\partial}{\partial\eta_2}\left[
        e^{-2i\psi_k(\eta,\eta_2)}
        \frac{\epsilon'(\eta_2)}{\omega_k(\eta_2)}
        \right]\\
        &\quad=-e^{-2i\psi_k(\eta,\eta_2)}r_k(\eta_2)[1+\epsilon(\eta_2)].
    \end{aligned}
    \label{app:phase_primitive}
\end{equation}
Integrating by parts and using
$\partial_{m^2}\psi_k(\eta,\eta)=0$ and
$\epsilon'(\eta_0)=0$, we find
\begin{equation}
    \begin{aligned}
        &\frac{1}{2i}\int_\eta^{\eta_0}
        \dd\eta_2\,(\partial_{m^2}e^{-2i\psi_k})
        r_k(1+\epsilon)\\
        &\quad=-\int_\eta^{\eta_0}\dd\eta_2\,
        e^{-2i\psi_k}\partial_{m^2}\omega_k
        \frac{\epsilon'}{\omega_k}.
    \end{aligned}
    \label{app:phase_derivative}
\end{equation}
Differentiating Eq.~\eqref{app:epsilon_integral} with respect
to $m^2$ and using Eq.~\eqref{app:phase_derivative}, we obtain
\begin{equation}
    \begin{aligned}
        \partial_{m^2}\epsilon(\eta)
        ={}&\frac{1}{2i}\int_\eta^{\eta_0}
        \dd\eta_1\,(e^{-2i\psi_k}-1)\\
        &\times\left[(1+\epsilon)\partial_{m^2}r_k
        +r_k\partial_{m^2}\epsilon\right]\\
        &-\int_\eta^{\eta_0}\dd\eta_1\,
        e^{-2i\psi_k}\partial_{m^2}\omega_k\frac{\epsilon'}{\omega_k}.
    \end{aligned}
    \label{app:mass_equation}
\end{equation}
Since $|e^{-2i\psi_k}-1|\leq2$ and
$|1+\epsilon(\eta)|\leq e^{\delta_k(\eta,\eta_0)}\leq C$, we have
\begin{equation}
    |\partial_{m^2}\epsilon(\eta)|
    \leq h_k(\eta)
    +\int_\eta^{\eta_0}
    \dd\eta_1\,|r_k||\partial_{m^2}\epsilon|,
    \label{app:mass_epsilon}
\end{equation}
where
\begin{equation}
    h_k(\eta)=\int_\eta^{\eta_0}\dd\eta_1
    \left[
        C|\partial_{m^2}r_k|
        +|\partial_{m^2}\omega_k|
        \frac{|\epsilon'|}{\omega_k}
    \right].
\end{equation}
By the smooth dependence of the solution of Eq.~\eqref{app:mode_eq}
on the parameter $m^2$, $\partial_{m^2}\epsilon$ is continuous
on the compact interval $[\eta,\eta_0]$. Since $h_k$ is nonincreasing,
Lemma~\ref{app:Gronwall} applied to
Eq.~\eqref{app:mass_epsilon} gives
\begin{equation}
    |\partial_{m^2}\epsilon(\eta)|
    \leq h_k(\eta)e^{\delta_k(\eta,\eta_0)}
    \leq C h_k(\eta).
    \label{app:mass_epsilon_bound}
\end{equation}
By condition~1 and Eq.~\eqref{app:phase_bound}, the integrand
defining $h_k$ admits an integrable majorant independent of
$k$, $\eta_0$, and $m^2$. Thus, $h_k(\eta)$ is uniformly
bounded and tends to zero as $\eta\to\eta_{\mathrm{out}}$,
uniformly in $k\geq k_0$, $\eta_0\geq\eta$, and $m^2$
in the neighborhood under consideration.

Combining Eqs.~\eqref{app:epsilon_integral}
and~\eqref{app:epsilon_prime}, we find
\begin{equation}
    \frac{\epsilon'}{\omega_k}
    =2i\epsilon+
    \int_\eta^{\eta_0}
    \dd\eta_1\,r_k(1+\epsilon).
    \label{app:epsilon_identity}
\end{equation}
Differentiating with respect to $m^2$ and using
Eqs.~\eqref{app:Olver_bounds}, \eqref{app:mass_ratio},
and~\eqref{app:mass_epsilon_bound}, together with
$|1+\epsilon|\leq C$ and $h_k(\eta_1)\leq h_k(\eta)$
for $\eta_1\geq\eta$, we obtain
\begin{equation}
    \begin{aligned}
        \frac{|\partial_{m^2}\epsilon'|}{\omega_k}
        \leq{}&\frac{e^{\delta_k(\eta,\eta_{\mathrm{out}})}-1}{2M^2}
        +2C h_k(\eta)\\
        &+C\int_\eta^{\eta_{\mathrm{out}}}\dd\eta_1\,
        |\partial_{m^2}r_k(\eta_1)|\\
        &+C h_k(\eta)\delta_k(\eta,\eta_{\mathrm{out}}).
    \end{aligned}
    \label{app:mass_epsilon_prime_bound}
\end{equation}
By condition~1 and the uniform bounds on $h_k$, each term
on the right-hand side is uniformly bounded and tends to
zero as $\eta\to\eta_{\mathrm{out}}$, uniformly in
$k\geq k_0$, $\eta_0\geq\eta$, and $m^2$.

It remains to take the limit
$\eta_0\to\eta_{\mathrm{out}}$. For clarity, we temporarily
write $\epsilon(\eta;\eta_0)$ to indicate the dependence
on the reference point. Let
\begin{equation}
    D(\eta):=|\epsilon(\eta;\eta_0)-\epsilon(\eta;\eta_{\mathrm{out}})|.
\end{equation}
Subtracting the two versions of Eq.~\eqref{app:epsilon_integral}
and using $|e^{-2i\psi_k}-1|\leq2$ and $|1+\epsilon|\leq C$,
we obtain
\begin{equation}
    D(\eta)\leq C\delta_k(\eta_0,\eta_{\mathrm{out}})
    +\int_\eta^{\eta_0}\dd s\,|r_k(s)|D(s).
\end{equation}
Lemma~\ref{app:Gronwall} then gives
\begin{equation}
    \begin{aligned}
        D(\eta)&\leq C\delta_k(\eta_0,\eta_{\mathrm{out}})
        e^{\delta_k(\eta,\eta_0)}\\
        &\leq C^2\delta_k(\eta_0,\eta_{\mathrm{out}}).
    \end{aligned}
    \label{app:reference_limit}
\end{equation}
The right-hand side tends to zero by condition~1.
Equation~\eqref{app:epsilon_prime} then implies that
$\epsilon'(\eta;\eta_0)$ also converges to
$\epsilon'(\eta;\eta_{\mathrm{out}})$ for fixed $\eta$ and $k$.

Finally, the bounds in Eqs.~\eqref{app:mass_epsilon_bound}
and~\eqref{app:mass_epsilon_prime_bound} admit a common
majorant $H(\eta)$, independent of $k$, $\eta_0$, and $m^2$,
which is bounded and tends to zero as
$\eta\to\eta_{\mathrm{out}}$. Applying the mean value inequality
to $\epsilon(\eta;\eta_0,m^2)$ as a function of $m^2$ and
using Eq.~\eqref{app:mass_epsilon_bound}, we obtain
\begin{equation}
    \begin{aligned}
        &|\epsilon(\eta;\eta_0,m^2+h)
        -\epsilon(\eta;\eta_0,m^2)|\\
        &\qquad\leq |h|H(\eta).
    \end{aligned}
\end{equation}
Taking $\eta_0\to\eta_{\mathrm{out}}$, dividing by $|h|$,
and letting $h\to0$, we obtain the same bound for
$|\partial_{m^2}\epsilon|$ at the limiting reference point.
Applying the same argument to $\epsilon'$ and using
Eq.~\eqref{app:mass_epsilon_prime_bound}, we obtain
\begin{equation}
    \begin{aligned}
        &|\epsilon'(\eta;\eta_0,m^2+h)
        -\epsilon'(\eta;\eta_0,m^2)|\\
        &\quad\leq |h|H(\eta)
        \sup_{0\leq t\leq1}\omega_k(\eta,m^2+th).
    \end{aligned}
\end{equation}
By continuity of $\omega_k$ in $m^2$, the same limiting
procedure yields
\begin{equation}
    |\partial_{m^2}\epsilon|,
    \qquad
    \frac{|\partial_{m^2}\epsilon'|}{\omega_k}
    \leq H(\eta),
\end{equation}
which proves the result.
\end{proof}

We now consider the correction to the boundary contribution
arising from the WKB approximation. Let
\begin{equation}
    K=
    \left[-i\partial_{m^2}\omega_k
    -\frac12\partial_{m^2}\left(\frac{\omega_k'}{\omega_k}\right)
    \right]U_k^2
\end{equation}
and
\begin{equation}
    \begin{aligned}
        \Delta K_{\mathrm{out}}
        ={}&(2\epsilon+\epsilon^2)K\\
        &+\left[(1+\epsilon)\partial_{m^2}\epsilon'
        -\epsilon'\partial_{m^2}\epsilon\right]U_k^2.
    \end{aligned}
\end{equation}

\begin{corollary}
\label{app:DeltaK}
Under the assumptions of
Proposition~\ref{app:mass_derivatives}, there exists a
function $\epsilon_{\mathrm{out},k_0}(\eta)$ such that
\begin{equation}
    |\Delta K_{\mathrm{out}}(\eta)|
    \leq\epsilon_{\mathrm{out},k_0}(\eta),
    \qquad\forall k\geq k_0,
\end{equation}
with
\begin{equation}
    \lim_{\eta\to\eta_{\mathrm{out}}}
    \epsilon_{\mathrm{out},k_0}(\eta)=0.
\end{equation}
\end{corollary}

\begin{proof}
Since $|U_k|^2=1/(2\omega_k)$, the definition of
$\Delta K_{\mathrm{out}}$ gives
\begin{equation}
    \begin{aligned}
        &|\Delta K_{\mathrm{out}}|
        \leq
        (2|\epsilon|+|\epsilon|^2)|K|\\
        &\quad+\frac{1+|\epsilon|}{2}
        \frac{|\partial_{m^2}\epsilon'|}{\omega_k}+\frac12\frac{|\epsilon'|}{\omega_k}
        |\partial_{m^2}\epsilon|.
    \end{aligned}
    \label{app:DeltaK_bound}
\end{equation}
In view of Eqs.~\eqref{app:Olver_bounds}
and~\eqref{app:mass_limits}, it suffices to show that
$K$ is uniformly bounded.

From the definition of $K$ and
Eq.~\eqref{app:mass_ratio},
\begin{equation}
    |K|
    \leq\frac{1}{4M^2}
    +\frac14\left|
    \frac{1}{\omega_k}
    \partial_{m^2}\left(\frac{\omega_k'}{\omega_k}\right)
    \right|.
    \label{app:K_bound}
\end{equation}
A direct calculation gives
\begin{equation}
    \begin{aligned}
        &\left[
        \frac{1}{\omega_k}
        \partial_{m^2}\left(\frac{\omega_k'}{\omega_k}\right)
        \right]'\\
        &\qquad=-2\partial_{m^2}r_k
        -2r_k\frac{\partial_{m^2}\omega_k}{\omega_k}.
    \end{aligned}
    \label{app:K_derivative}
\end{equation}
By Eq.~\eqref{app:frequency},
\begin{equation}
    \frac{1}{\omega_k}
    \partial_{m^2}\left(\frac{\omega_k'}{\omega_k}\right)
    =\frac{aa'}{\omega_k^3}
    -\frac{a^2(\omega_k^2)'}{2\omega_k^5}.
\end{equation}
Fix $\eta_*\in(\eta_{\mathrm f},\eta_{\mathrm{out}})$.
Integrating Eq.~\eqref{app:K_derivative} between $\eta_*$ and
$\eta$ and using Eq.~\eqref{app:mass_ratio}, we obtain
\begin{equation}
    \begin{aligned}
        &\left|\frac{1}{\omega_k}
        \partial_{m^2}\left(\frac{\omega_k'}{\omega_k}\right)
        \right|\\
        &\quad\leq\left[
        \frac{|aa'|}{\omega_{k_0}^3}
        +\frac{a^2|(\omega_{k_0}^2)'|}{2\omega_{k_0}^5}
        \right]_{\eta_*}\\
        &\qquad+\int_{\eta_{\mathrm f}}^{\eta_{\mathrm{out}}}
        \dd\eta_1
        \left(
        2|\partial_{m^2}r_k|+\frac{|r_k|}{M^2}
        \right),
    \end{aligned}
\end{equation}
where we have used $\omega_k\geq\omega_{k_0}$ and the fact
that $(\omega_k^2)'$ is independent of $k$ to bound the
contribution at $\eta_*$. Condition~1 then gives the
required uniform bound. The result follows by taking
$\epsilon_{\mathrm{out},k_0}(\eta)=
\sup_{k\geq k_0}|\Delta K_{\mathrm{out}}(\eta)|$.
\end{proof}

If $r_k$ vanishes identically on
$(\eta_{\mathrm f},\eta_{\mathrm{out}})$ for all $m^2$
in a neighborhood of the mass under consideration,
then Eq.~\eqref{app:epsilon_integral} implies that
$\epsilon$ and its mass derivatives vanish identically.
In this case, $\Delta K_{\mathrm{out}}=0$, and
condition~3 is unnecessary.

\bibliographystyle{apsrev4-2}
\bibliography{references}

\end{document}